\documentclass[11pt,a4paper]{article}
\usepackage[margin=26mm,top=24mm,bottom=25mm]{geometry}
\usepackage[T1]{fontenc}
\usepackage{lmodern,microtype,mathtools,amssymb,amsthm,booktabs,enumitem}
\usepackage{xcolor,tikz,caption}
\usetikzlibrary{calc,arrows.meta,positioning}
\definecolor{navy}{HTML}{153654}
\definecolor{sea}{HTML}{006F68}
\definecolor{ember}{HTML}{B23E18}
\definecolor{graytext}{HTML}{465C72}
\usepackage[colorlinks=true,urlcolor=sea,citecolor=sea,linkcolor=navy,
  pdfauthor={Morteza Alimi, Jaros\l aw Byrka, Tobias M\"omke},
  pdftitle={The Cut LP for Weighted Tree Augmentation Has Integrality Gap Below Two}]{hyperref}
\usepackage{bookmark}
\newtheorem{theorem}{Theorem}[section]
\newtheorem{lemma}[theorem]{Lemma}
\newtheorem{proposition}[theorem]{Proposition}
\newtheorem{corollary}[theorem]{Corollary}
\theoremstyle{definition}
\newtheorem{definition}[theorem]{Definition}
\newcommand{\topic}[1]{\par\smallskip\noindent\textbf{#1.}\enspace}
\newcommand{\question}[1]{\par\smallskip\noindent\textbf{#1}\enspace}
\newcommand{\step}[1]{\par\smallskip\noindent\emph{#1.}\enspace}
\newcommand{\E}{\mathbb E}
\newcommand{\Cut}{\textup{(Cut)}}
\newcommand{\pos}[1]{\left[#1\right]_+}
\newcommand{\roundfactor}{1.85998001}
\newcommand{\good}{\mathcal G}
\newcommand{\leanfile}[2]{\href{https://github.com/Alimi-Moemke-Research/wtap-lean/blob/v1.0.0/#1.lean}{\texttt{#2}}}
\newcommand{\corefile}[1]{\leanfile{Uniform/Frontier/#1}{#1}}
\tikzset{pt/.style={circle,fill=navy,inner sep=2pt},
 guide/.style={draw=graytext!75,dashed,line width=.55pt},
 pilot/.style={draw=sea,line width=2.2pt},
 delay/.style={draw=ember,line width=2.2pt},
 tree/.style={draw=navy!80,line width=.95pt},
 ftxt/.style={font=\small\sffamily,text=navy}}
\setlist{nosep,topsep=4pt,itemsep=3pt,leftmargin=1.7em}
\title{
The Cut LP for Weighted Tree Augmentation\\Has Integrality Gap Below Two}
\author{Morteza Alimi \and Jaros\l aw Byrka \and Tobias M\"omke}
\date{}
\begin{document}
\begin{center}
{\LARGE The Cut LP for Weighted Tree Augmentation\\Has Integrality Gap Below Two\par}
\medskip
{\large Morteza Alimi\qquad Jaros\l aw Byrka\qquad Tobias M\"omke\par}
\end{center}
\begin{abstract}
The Cut LP for weighted tree augmentation has one constraint for each
tree edge. It requires the links covering that edge to have total
fractional value at least one. We prove that the integrality gap of this
relaxation is at most $\roundfactor$ for arbitrary nonnegative link costs.
More precisely, given any feasible solution $x$, we obtain a distribution
on augmentations in which each link $\ell$ is chosen with probability at
most $\roundfactor\,x_\ell$. The improvement over two is independent
of the smallest positive entry of $x$.

Root the tree and split each link path at its highest vertex.
Rounding the two arms separately loses a factor of two. We expand
the tree so that each vertex has at most two children. For links
with the same highest vertex, the coverage constraints then form
two laminar families, allowing us to round these links jointly.
We reserve part of each link's probability budget for later purchases.
Keeping the first unit of fractional coverage on each edge in top-down
order tells us how long a purchase can wait. We find one schedule
that works simultaneously for all edges.

For rational costs we obtain a deterministic polynomial-time algorithm.
We have formalized the proof in Lean, including the numerical bound,
the optimization of the Cut LP and the polynomial running time in the
Turing machine model.
\end{abstract}

\section{Introduction}

How much does it cost to protect a tree against the failure of any one
of its edges? In the \emph{Weighted Tree Augmentation Problem} (WTAP)
we are given a tree $T=(V,E)$ and a family $L$ of additional edges,
called \emph{links}, with nonnegative costs $c_\ell$. We want to find
a set $F\subseteq L$ of minimum cost such that $(V,E\cup F)$ is
2-edge-connected. We call such a set an \emph{augmentation}.

A link $\ell$ covers the edges of the unique path $P_\ell$ in $T$
between its endpoints. Upon deletion of a tree edge $e$, precisely the
links covering $e$ connect the two resulting components. Deleting a
link leaves the tree intact. Thus $F$ is an augmentation if and only
if its paths cover $E$. This gives the following natural relaxation,
usually called the \emph{Cut LP}.
\begin{equation*}
 \min\left\{ \sum_{\ell\in L} c_\ell x_\ell \ \middle|\
       \sum_{\ell:e\in P_\ell} x_\ell\ge 1\quad(e\in E),\quad x\ge 0
       \right\}.
 \tag{Cut}\label{eq:cut}
\end{equation*}

We recall the standard up-link proof that the integrality gap of
\Cut\ is at most two (see \cite[full version, Section~2.2]{CDKS}
and, for the underlying reduction, \cite{CN,TZ}). Root the tree and split each link path at the lowest common
ancestor of its endpoints. We obtain two paths directed away from
the root, each of which we give the value and cost of the original
link. The resulting covering LP is integral since its constraint
matrix is a network matrix. Replacing each selected path by its
original link gives an augmentation. Where do we lose the factor of
two? We pay for both paths, even though buying either of them covers
the other one as well.

Can we save a constant fraction of this second payment? Iglesias and
Ravi~\cite[Theorem~3.1]{IR} showed how to do so if the positive entries of $x$ are
bounded away from zero. Their guarantee is $2/(1+\alpha)$ if
$x_\ell\ge\alpha$ for every $\ell$ in the support of $x$, where
$0<\alpha\le 1$. For arbitrary costs, Cohen-Addad, Drygala, Klein and
Svensson~\cite[full version, Section~4.3]{CDKS} obtained a randomized approximation ratio below
$1.49$ by rounding a stronger LP. They pointed out that even an upper bound strictly below
two on the integrality gap of \Cut\ was missing. We give such a bound.

\begin{theorem}\label{thm:main}
Let $T$ be a finite tree and let $x$ be any feasible real solution
of \Cut. There is a distribution on augmentations $F$ such that
\[
           \Pr[\ell\in F]\le \roundfactor\,x_\ell
                    \qquad\text{for every }\ell\in L.
\]
\end{theorem}

The distribution depends only on the tree, the links and $x$. For
any nonnegative costs $c$, linearity of expectation gives
$\E[c(F)]\le\roundfactor\,c^\top x$. In particular, some member
of the support satisfies the bound, also when $c^\top x=0$.

\begin{corollary}\label{cor:gap}
The integrality gap of the Cut LP for WTAP is at most $\roundfactor$.
\end{corollary}

\begin{theorem}\label{thm:time}
For nonnegative rational costs there is a deterministic polynomial-time
algorithm that reports infeasibility exactly when no augmentation exists.
Otherwise it returns an augmentation
$F$ satisfying
\[
      c(F)\le \roundfactor\, c^\top x
          \qquad\text{for every feasible real solution $x$ of \Cut.}
\]
\end{theorem}

The algorithm computes an optimum solution of \Cut, constructs a
distribution of polynomial support and returns a cheapest member of
its support. We prove the running time in the bit model. The number
of digits in the factor comes from a finite calculation with integers.
A single quartic polynomial already gives the bound $47/25=1.88$.
We give both calculations. In Section~\ref{sec:limits} we show that
no choice of the functions in our rounding theorem gives a factor
of $7/4$ or smaller.

\subsection{Overview of the techniques}\label{sec:overview}

Consider a link $\ell$ of fractional value $x_\ell$. We call the two
paths obtained by splitting $P_\ell$ the \emph{arms} of $\ell$. We process the vertices from
the root down. A link is \emph{born} when we visit the common upper
endpoint of its arms. As in the coloring algorithm of Iglesias and
Ravi~\cite[Algorithm~1]{IR}, we may think of the partial solutions as colors, each
with a certain probability. An edge is missing in a color if none of
the links bought in this color covers the edge. The probability of
these colors is the \emph{deficit} of the edge.

\question{In which colors should we buy a link?}
On one arm the answer is easy. Every link bought so far that covers an
edge on this arm also covers all edges above it on the arm. Hence the
sets of colors missing an edge grow by inclusion as we go down the arm.
Buying the new link first in the colors missing the most edges of
this arm gives the largest possible decrease of every deficit on it.
We call this a \emph{repair}. Spending $x_\ell$ on each arm gives
another proof of the bound of two.

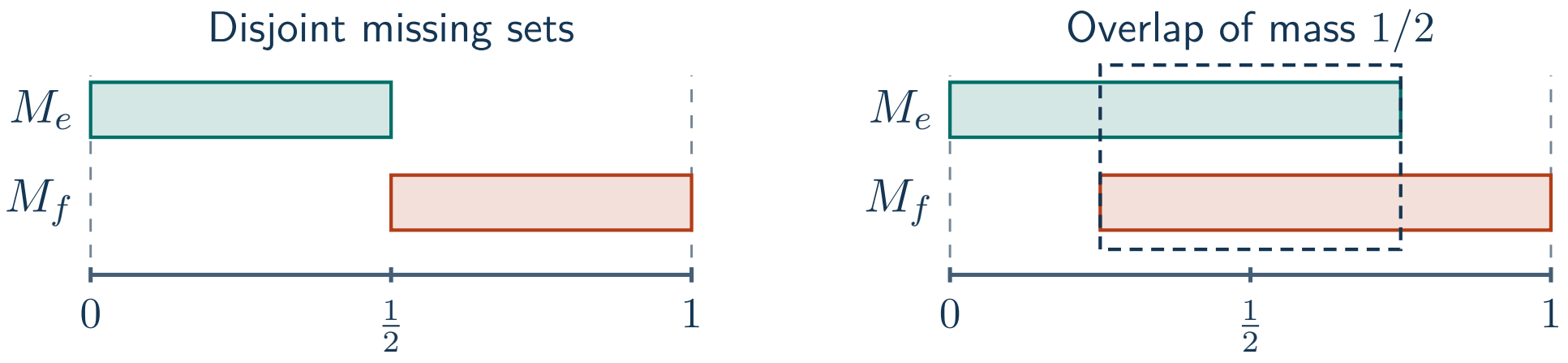
\begin{figure}[htbp]
\centering
\begin{tikzpicture}[x=4.9cm,y=.56cm]
\foreach \x/\titletext/\a/\b in {0/Disjoint missing sets/.5/.5,1.43/{Overlap of mass $1/2$}/.75/.25}{
\begin{scope}[shift={(\x,0)}]
\node[ftxt] at (.5,3.55) {\titletext};
\draw[tree] (0,0)--(1,0);
\foreach \u/\s in {0/0,.5/{\frac12},1/1}
  \draw[tree] (\u,.11)--(\u,-.11) node[below,navy,font=\small] {$\s$};
\draw[guide] (0,.25)--(0,2.9) (1,.25)--(1,2.9);
\path[fill=sea!17,draw=sea,thick] (0,2) rectangle (\a,2.8);
\path[fill=ember!16,draw=ember,thick] (\b,.65) rectangle (1,1.45);
\node[left,navy] at (0,2.4) {$M_e$};
\node[left,navy] at (0,1.05) {$M_f$};
\end{scope}}
\draw[navy,thick,densely dashed] (1.68,.37) rectangle (2.18,3.05);
\end{tikzpicture}
\caption{A link covers $e$ on one arm and $f$ on the other. The
interval represents all colors. On the right, buying the link in the
dashed interval helps both edges.}\label{fig:colors}
\end{figure}

The two arms can give conflicting orders (Figure~\ref{fig:colors}).
Two edges of deficit $1/2$ may have disjoint missing sets. If both
deficits are $3/4$, the overlap is at least $1/2$, so spending $1/2$
there reduces \emph{both} deficits by $1/2$. Which savings can we
realize simultaneously along both arms? How do we keep links born
together from all paying for the same edge in the same colors?

\topic{Coordinating the purchases}
For one link we have two chains of missing sets. We prove that a
collection of suitably normalized demands on these chains can be met
as soon as they can be met for each pair of edges, one on either arm.
To coordinate different links we first make the tree binary. For the
links born at a vertex, the coverage constraints then form two
\emph{laminar families}, one for each child. This allows us to round the
fractional purchases in each color jointly, without losing any coverage.

\topic{Postponing the repairs}
We give $\ell$ a budget of $g x_\ell$ for the shared purchase at birth
and $2\mu x_\ell$ for repairs. Why wait? Suppose an edge has deficit
$0.6$ and the next shared purchase halves whatever deficit it finds.
Repairing $0.2$ before that purchase leaves $(0.6-0.2)/2=0.2$,
whereas repairing afterwards leaves $0.6/2-0.2=0.1$. But once we
pass a vertex, later repairs can no longer guarantee progress above it.

For each edge we keep the first unit of fractional coverage in order
of birth. This single rule answers two questions. First, splitting each link
at the boundaries of these units gives
pieces, each needed only on a suffix of either arm. We can wait until
we reach the beginning of this suffix. Second, at most one unit of
previously activated mass can continue into the two branches of a fork
\emph{together}. Thus if earlier repairs have made sharing difficult
on one side, there is less such mass on the other side. We use this
fact twice, to divide the shared budget between the branches and to
find a single schedule for the repairs.

\topic{Putting the two steps together}
We compare each deficit with a target depending on the retained
mass born so far and the part already activated. An early surplus
of repairs can lose value. If an edge finishes uncovered in some
colors, we look back to the last time its deficit was at or below
its target. We must bound the shortfall in repairs from that time
on, so we ask for a bound on every suffix. For any prices on the
suffixes we can meet the weighted bound by letting each piece use
its most valuable repair option. Separation gives one schedule
for all edges.

\subsection{Related work}

Cheriyan, Jord\'an and Ravi~\cite{CJR} studied the equivalent
problem of covering a laminar family and conjectured an integrality
gap of at most $4/3$. Cheriyan, Karloff, Khandekar and K\"onemann
\cite{CKKK} gave a family of unit-cost instances with gap tending to
$3/2$. For unit costs, Nutov~\cite[Theorem~2]{Nutov} proved an upper
bound of $28/15$. Corollary~\ref{cor:gap} improves this bound even
for unit costs. Our main interest is in arbitrary costs.

Frederickson and J\'aJ\'a~\cite{FJ} gave the first 2-approximation
for WTAP. A factor of two relative to \Cut\ also follows from
Jain's iterative rounding theorem~\cite{Jain}.
Adjiashvili~\cite{Adj} obtained a better-than-two approximation
for costs in $[1,M]$ for every fixed $M$. Fiorini, Gro\ss,
K\"onemann and Sanit\`a~\cite{FGKS} introduced the Odd Cut LP and
proved its integrality for instances consisting of up-links and
cross-links. Since this LP strengthens \Cut, Corollary~\ref{cor:gap}
also bounds its integrality gap. Our proof uses only the fundamental
tree cuts of the given instance.

Traub and Zenklusen~\cite{TZ} first broke the factor of two for
arbitrary costs by a relative greedy algorithm and subsequently
obtained a $(1.5+\varepsilon)$-approximation by local search. The stronger relaxation of Cohen-Addad et
al.~\cite{CDKS} enforces consistency of distributions on overlapping
local structures. Their approximation ratio is smaller than the
lower bound of $3/2$ for \Cut. Our question is how well we can round
an arbitrary solution of \Cut\ itself.

By separation, a gap bound $\rho$ for \Cut\ valid for all
nonnegative costs implies that, for each feasible $x$, the vector
$\rho x$ dominates a convex combination of incidence vectors of
augmentations (see Goemans~\cite[Lemma~2]{Goemans} and Carr and
Vempala~\cite{CV}). Here we construct the distribution directly. Its intermediate marginals
and the probabilities of missing individual edges are used throughout
the proof.

\section{When can a repair wait?}\label{sec:model}

All trees and link families are finite. The tree has at least one
vertex. We distinguish links by their labels, so parallel links cause
no difficulty. A link whose endpoints coincide covers no edge and
can be omitted. We write $[z]_+=\max\{z,0\}$.

\topic{Binary expansion}
Root $T$ at an arbitrary vertex. For each vertex $v$ with children
$u_1,\ldots,u_h$, make a path $v=v_0,v_1,\ldots,v_h$ and attach
$u_i$ to $v_i$ by the original edge $vu_i$. The endpoints of all
original links stay at the original vertices. For each new path edge
add a parallel link of cost zero and value one. Each vertex now has
at most two children. Contracting the new edges recovers the original
tree, and each original edge induces the same cut on the original
vertices as before. Thus $x$ extends to a feasible solution, and we
can project any augmentation back by discarding the new links. This
is a variant of the binary reduction of Iglesias and
Ravi~\cite[Theorem~2.1]{IR}.

Until we discuss the running time, $T,E,L$ refer to the expanded
instance. Fix an order of the vertices in which parents precede
children. A \emph{stage} is the visit to a vertex $v$ in this order.
For a link $\ell$, let $b(\ell)$ be the lowest common ancestor of its
endpoints, its \emph{birth vertex}. Either arm may be empty. At stage
$v$ we first make a shared purchase of links born at $v$ and then
perform the repairs scheduled at $v$. An outcome is a set of links
already bought. Initially the empty set has probability one.

\begin{lemma}[Repair]\label{lem:repair}
Suppose that we have bought only links born at or before $v$. Let
$S$ be a downward path starting at $v$ contained in the path of a
link $\ell$ born at or before $v$. For any $b\ge 0$, we can increase
the marginal of $\ell$ by at most $b$ and change the deficit $D_e$
of every edge $e\in S$ to $[D_e-b]_+$. No other marginal changes
and no deficit increases.
\end{lemma}
\begin{proof}
A link bought so far that covers an edge of $S$ must have been born
at $v$ or an ancestor of $v$. Its intersection with $S$ is a prefix.
Order the outcomes by the length of the prefix they cover, shortest
first. The outcomes missing any one edge form an initial segment.
Insert $\ell$ in the first $\min\{1,b\}$ units of probability, splitting
at most one outcome. Of the mass missing $e$, exactly $\min\{D_e,b\}$
now covers it.
\end{proof}

We will apply the lemma also when $S$ is only the lower part of an
arm. Every purchase inserts the entire link. Only the progress
guaranteed on $S$ will enter the analysis.

\subsection{The first unit of coverage}\label{sec:first}

Order the links by birth, breaking ties arbitrarily but consistently
on all edges. For each $e$, take the first unit of mass among the
links covering $e$. In other words, the amount we \emph{retain} from
$\ell$ on $e\in P_\ell$ is
\[
  x_\ell(e)=\min\left\{x_\ell,\,
  \left[1-\sum_{h\text{ before }\ell:\ e\in P_h}x_h\right]_+\right\}.
\]
View $\ell$ as an interval of length $x_\ell$. Retain its initial
interval of length $x_\ell(e)$ and cut at all the resulting endpoints.
Call the positive-length intervals between successive cuts \emph{pieces}.
Write $\xi_i$ for the mass of piece $i$. It has the same full path
$P_i$ and birth vertex $b(i)$ as its link. From now on purchases are
made on pieces. At the end we take a link if we bought at least one
of its pieces.

\begin{lemma}\label{lem:keep}
There are at most $|L|+|E|$ pieces. On each edge their retained mass
is one. On either arm of a piece the edges retaining it form a suffix.
\end{lemma}
\begin{proof}
Each edge cuts at most one link in its interior, and feasibility
ensures that it retains a full unit. For two edges $e,f$ in this order
down an arm of $\ell$, any earlier link covering $f$ covers $e$ as
well. Thus $x_\ell(e)\le x_\ell(f)$.
\end{proof}

A nonempty retained suffix \emph{activates} at the upper endpoint of
its first edge. We have four options for spending the repair budget of
a piece, two for each arm. We may repair the full arm at birth or its
retained suffix at activation. An option with an empty path has no
effect. We may split the budget among these options in any proportions.

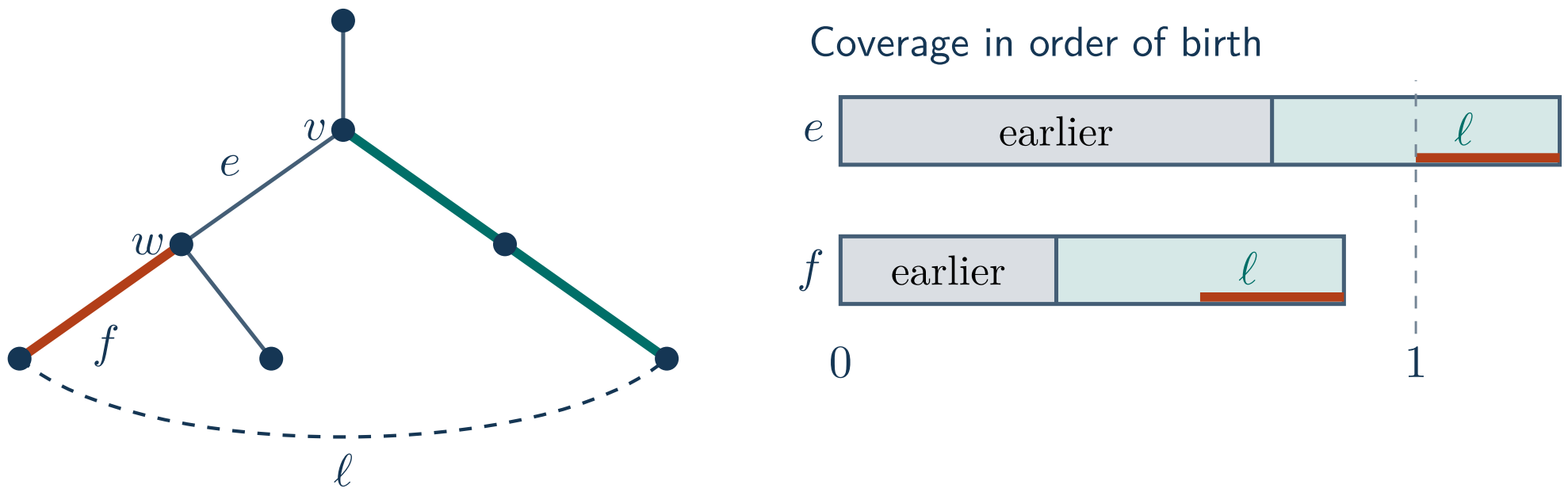
\begin{figure}[!htbp]
\centering
\begin{tikzpicture}[x=1cm,y=.83cm]
\draw[tree] (0,3.8)--(0,2.7)--(-1.35,1.55)--(-2.7,.4)
               (0,2.7)--(1.35,1.55)--(2.7,.4);
\draw[tree] (-1.35,1.55)--(-.6,.4);
\draw[pilot] (0,2.7)--(1.35,1.55)--(2.7,.4);
\draw[delay] (-1.35,1.55)--(-2.7,.4);
\draw[navy,thick,dashed] (-2.7,.4) ..controls (-1.7,-.65) and (1.7,-.65).. (2.7,.4)
 node[pos=.5,below] {$\ell$};
\foreach \p in {(0,3.8),(0,2.7),(-1.35,1.55),(-2.7,.4),(-.6,.4),(1.35,1.55),(2.7,.4)}
 \node[pt] at \p {};
\node[left,navy] at (0,2.7) {$v$};
\node[left,navy] at (-1.35,1.55) {$w$};
\node[above left,navy] at (-.72,2.08) {$e$};
\node[below right,navy] at (-2.23,.9) {$f$};
\begin{scope}[shift={(4.15,0)}]
\node[ftxt,anchor=west] at (-.4,3.55) {Coverage in order of birth};
\foreach \y/\len/\ed in {2.35/3.6/e,.95/1.8/f}{
\fill[graytext!20] (0,\y) rectangle (\len,\y+.68);
\fill[sea!16] (\len,\y) rectangle (\len+2.4,\y+.68);
\draw[tree] (0,\y) rectangle (\len+2.4,\y+.68);
\draw[tree] (\len,\y)--(\len,\y+.68);
\node[left,navy] at (0,\y+.34) {$\ed$};
\node[font=\small] at (.5*\len,\y+.34) {earlier};
\node[sea] at (\len+1.6,\y+.36) {$\ell$};}
\draw[delay] (3,1.02)--(4.2,1.02) (4.8,2.42)--(6,2.42);
\draw[guide] (4.8,.65)--(4.8,3.2);
\node[below,navy] at (4.8,.67) {$1$};
\node[below,navy] at (0,.67) {$0$};
\end{scope}
\end{tikzpicture}
\caption{A link of mass $1/2$ is preceded by mass $3/4$ on $e$ and
$3/8$ on $f$. Only its first half is retained on $e$, whereas $f$
retains the whole link. The marked second half activates at $w$ on
the left and, in this example, at $v$ on the right. The bars stop
at $\ell$. Later links supply at least $1/8$ more on $f$.}\label{fig:piece}
\end{figure}

\topic{Four quantities on an edge}
Fix $e$ and a stage $v$. We record when the mass retained on $e$
was born and when it activated. In the following table each entry
denotes the corresponding mass.
\[
\begin{array}{c|cc}
 &\text{strictly before }v&\text{at }v\\ \hline
 \text{born}&r&a\\
 \text{activated on the arm containing }e&q&d
\end{array}
\]
\noindent When necessary we write $r_e(v)$, and
similarly for the others. The state changes from $(r,q)$ to
$(r+a,q+d)$. We have $0\le q\le r\le 1$, the initial state is $(0,0)$
and the final state is $(1,1)$. Write
\[
             A_e(v)=\sum_{i:b(i)=v,\ e\in P_i}\xi_i
\]
for the \emph{full} mass born at $v$ that covers $e$. The distinction
between $a$ and $A_e(v)$ is useful. We require progress only for $a$,
but all of $A_e(v)$ is available to make this progress.
In Figure~\ref{fig:piece}, follow edge $f$. At $v$ the link $\ell$
contributes $1/2$ to $a$ but only $1/4$ to $d$. At $w$ it contributes
nothing to $a$ and the remaining $1/4$ to $d$.

\begin{lemma}[Mass at a fork]\label{lem:fork}
Let $m,n$ be the values of $q_e(v)$ on the two edges leaving $v$,
using zero for a missing edge. Then $m+n\le 1$. Within either branch
below $v$, the sum of the values of $q_e(v)$ on the edges leaving
any vertex is at most the value on its entering edge.
\end{lemma}
\begin{proof}
A retained suffix activated strictly before $v$ and using an edge
below $v$ must have started strictly above $v$. It continues along
a path and hence uses at most one child edge at every vertex.
At $v$ these suffixes all use the entering edge, which retains one
unit. At the root there are no earlier suffixes.
\end{proof}

In particular the value of $q$ anywhere in the first branch is at
most $m$. The corresponding bound in the second branch is $n$.
This will allow us to choose different rules for the two branches.

\subsection{A sufficient condition for rounding}\label{sec:conditions}

Our target for the deficit is $T=Y(r,q)-\mu q$. A repair of size
$\mu d$ accounts for the linear term as new mass activates. What
pays for the drop in $Y$ when new mass is born? On the first branch
we use a shared purchase and a bonus repair, governed by $W$ and $P$,
respectively. The second branch uses $Z$ and $Q$. For a first reading
take $P(q)=Q(q)=kq$. Then $P(m)+Q(n)=k(m+n)\le k$.
We allow a shortfall of $k$ on any suffix, so we aim to finish with
$T\le-k$. Section~\ref{sec:scalar} gives the explicit functions.

\begin{definition}\label{def:conditions}
Let $g,\mu,k\ge0$. A \emph{potential} $Y(r,q)$ on $0\le q\le r\le1$
is continuous in $r$ for fixed $q$, nondecreasing in $q$ for fixed $r$,
and satisfies
\begin{equation}\label{eq:end}
     Y(r,q)\le 1,\qquad Y(0,0)=1,\qquad Y(1,1)\le\mu-k.
\end{equation}
We call the parameters and the potential \emph{admissible} if for
every $m,n\ge0$ with $m+n\le1$ there are functions $(W,P)$ and
$(Z,Q)$ for the two branches with the following properties.
\begin{enumerate}[label=\textup{(\roman*)}]
\item The functions $W,Z$ are nondecreasing on $[0,1]$, vanish at
zero and satisfy
\begin{equation}\label{eq:comp}
               W(t)+Z(1-t)\le g \qquad(0\le t\le 1).
\end{equation}
\item The functions $P,Q$ are nonnegative and superadditive on
$[0,m]$ and $[0,n]$, respectively, vanish at zero and satisfy
\begin{equation}\label{eq:budget}
                         P(m)+Q(n)\le k .
\end{equation}
For instance, $P(s)+P(t)\le P(s+t)$ for $s,t\ge0$ with $s+t\le m$.
\item For $0\le q\le m$, $q\le r$ and $0<a\le 1-r$ we have
\begin{equation}\label{eq:step}
 Y(r,q)-Y(r+a,q)
       \le a\, W\bigl(\pos{Y(r,q)-\mu q}\bigr)+\min\{\mu a,P(q)\}.
\end{equation}
The same holds for the second branch with $(n,Z,Q)$ in place of
$(m,W,P)$.
\end{enumerate}
\end{definition}

\begin{theorem}[Binary rounding]\label{thm:binary}
For any admissible $g,\mu,k,Y$, the conclusion of
Theorem~\ref{thm:main} holds with factor $g+2\mu$.
\end{theorem}

Choose the functions once per vertex using Lemma~\ref{lem:fork}.
Use the same pair on every edge of the corresponding branch during
that visit. On the first branch, choose the bonus
$\eta=\min\{\mu a,P(q)\}$. An increase in $q$ can only help in the
$Y$ term. We write $R$ for the repair request and $\Delta$ for
the drop in $Y$ at fixed $q$ after subtracting the bonus.
\begin{equation}\label{eq:request}
 R=\mu d+\eta,\qquad
 \Delta=Y(r,q)-Y(r+a,q)-\eta .
\end{equation}
We use the analogous definitions in the second branch. On an edge
outside the branches $a=d=0$ and we set $R=\Delta=0$.

If the actual deficit $D$ already lies below $T$, we can reduce
our demand on the shared purchase by this difference. The gain we
ask it to achieve is
\begin{equation}\label{eq:gain}
                     G(D)=\pos{\Delta-\pos{T-D}} .
\end{equation}
For example, if $D=T$ we ask for $[\Delta]_+$, while for
$D\le T-\Delta$ and $\Delta\ge0$ we ask for nothing.
Section~\ref{sec:shared} shows that the shared purchase can provide
these gains. Section~\ref{sec:schedule} shows how to meet the repair
requests up to a total shortfall of $k$ on each suffix of stages.
Section~\ref{sec:assembly} then proves Theorem~\ref{thm:binary}.

\section{Sharing one purchase between two arms}\label{sec:shared}

Fix a vertex $v$. Call the pieces born at $v$ \emph{fresh} and let
$I$ be their set. Write $\Omega$ for the current support, $p_o>0$
for the probability of outcome $o$, and $M_e$ for the set of outcomes
missing $e$. Thus $D_e=\sum_{o\in M_e}p_o$. We suppress the stage
$v$ and write $A_e$ for the full fresh mass on $e$ and
$G_e=G_e(D_e)$ for the gain in~\eqref{eq:gain}.

\begin{lemma}[Shared purchase]\label{lem:shared}
Suppose that the current outcomes use only pieces born strictly before
$v$. At stage $v$ we can decrease each deficit $D_e$ by at least $G_e$
while buying each fresh piece $i$ with probability at most $g\xi_i$.
\end{lemma}

We first describe what can be done in a single outcome. We then
show how to distribute the budget of each piece among the outcomes.

\subsection{Buying several links in the same outcome}

Suppose we are given nonnegative numbers $y_i$ for the fresh pieces.
Think of $y_i$ as an upper bound on the conditional probability of
buying $i$ in the outcome under consideration. The probability of
covering $e$ by a new purchase is at most
\[
           \min\{1,y(I_e)\},\qquad I_e=\{i\in I:e\in P_i\},
           \quad y(I_e)=\sum_{i\in I_e}y_i .
\]
In general we cannot attain these bounds simultaneously. For example,
consider three leaves of a star and a link of value $1/2$ between
each pair of leaves. Every edge has load one, but a cover needs two
links and our expected number of links would be at most $3/2$.

\begin{lemma}\label{lem:laminar}
For the fresh pieces at a vertex of a binary tree there is a distribution
on subsets of $I$ with marginals at most $y_i$ that attains the above
bound for every edge.
\end{lemma}
\begin{proof}
The sets $I_e$ in either child branch form a laminar family. Indeed,
if two edges in the same branch belong to one fresh path, they occur
on the same arm. Every fresh path using the lower edge uses the
upper one.

By a theorem of Edmonds on the union of two laminar families
(see \cite[Theorem~41.11]{Schrijver}), the incidence matrix of
the sets $I_e$ is totally unimodular. To see this, take any subset of rows. In the first family
give its maximal rows sign $+1$ and alternate signs down the inclusion
chains. Order equal rows consecutively on a chain. In the second
family start with $-1$. Each column now has signed sum in
$\{-1,0,1\}$, so the Ghouila-Houri criterion applies~\cite[Theorem~5.21]{Schrijver}.

Add a private column for each edge $e$ covering only $e$, and give
it value $[1-y(I_e)]_+$. Cap each $y_i$ at one. This point belongs
to the unit box and covers every row. The additional columns and box
constraints preserve total unimodularity. Decompose the point into
a convex combination of integral covers and discard the private
columns. The probability of missing $e$ is at most the value of its
private column, as required.
\end{proof}

\topic{A sufficient condition for the offers}
Let $z_{io}\ge0$ be the amount offered per unit of piece $i$ in
outcome $o$. We apply Lemma~\ref{lem:laminar} with $y_i=\xi_i z_{io}$
separately in each outcome. Our budget is respected if
$\sum_o p_o z_{io}\le g$ for every $i$. For $A_e>0$ we have
\begin{equation}\label{eq:clip}
 \sum_{i\in I_e}\xi_i\min\{z_{io},1/A_e\}
 \le \min\left\{1,\sum_{i\in I_e}\xi_i z_{io}\right\}.
\end{equation}
Indeed, the sum on the left is bounded both by the offered mass
and by $\sum_{i\in I_e}\xi_i/A_e=1$. It therefore suffices to find,
\emph{separately for each piece} $i$, offers satisfying
\begin{equation}\label{eq:quota}
  \sum_o p_o z_{io}\le g,\qquad
  \sum_{o\in M_e}p_o\min\{z_{io},1/A_e\}\ge G_e/A_e
                       \quad(e\in P_i).
\end{equation}
Multiplying the second inequality by $\xi_i$ and summing over $I_e$
gives a decrease of at least $G_e$ by~\eqref{eq:clip}. When $A_e=0$,
we have $a=0$ and $G_e=0$.

\subsection{An allocation lemma for two chains}

Fix a single piece $i$. Put $h_e(o)=p_o/A_e$ for $o\in M_e$ and
$h_e(o)=0$ otherwise. We can now write the summands in~\eqref{eq:quota}
as $\min\{p_o z_{io},h_e(o)\}$. The vectors $h_e$ on each arm form
a chain in the componentwise order. In fact, down an arm the sets
$M_e$ grow by inclusion and the full fresh mass $A_e$ can only
decrease. To see why we need the full mass, suppose in
Figure~\ref{fig:piece} that $\ell$ is the only link born at $v$
using $e$ or $f$. Then $A_e=A_f=1/2$, but the retained fresh
mass increases from $1/4$ on $e$ to $1/2$ on $f$.

\begin{lemma}[Two chains]\label{lem:two}
Let $(h_i)_{i\in I}$ and $(h_j)_{j\in J}$ be two finite chains of
nonnegative vectors on a finite set $\Omega$, with disjoint index
sets. Given quotas $u_i$ and budget $g\ge0$, there is a vector
$w\ge0$ with
\[
 \sum_o w_o\le g,\qquad
 \sum_o\min\{w_o,h_i(o)\}\ge u_i\quad(i\in I\cup J)
\]
if and only if
\begin{align}
 u_i&\le\min\left\{g,\sum_o h_i(o)\right\}
                                      &&(i\in I\cup J),\label{eq:one}\\
 u_i+u_j&\le g+\sum_o\min\{h_i(o),h_j(o)\}
                                      &&(i\in I,\ j\in J).\label{eq:pair}
\end{align}
\end{lemma}
\begin{proof}
Necessity follows by charging at most $w_o$ once and the overlap
$\min\{h_i(o),h_j(o)\}$ once. For sufficiency, the case
$\Omega=\varnothing$ follows from~\eqref{eq:one}. Otherwise add at
the bottom of each chain the zero vector with quota zero, and at
the top a common vector dominating every row and the constant $g$,
with quota $g$. The new pair inequalities hold by~\eqref{eq:one}.
It suffices to preserve all pair inequalities and these special rows.

Fix a coordinate $o$. We want to spend $w$ there, delete the coordinate,
subtract $w$ from the budget and subtract $\min\{w,h_i(o)\}$ from
each quota. Allowing a residual quota to become negative is convenient.
Write $a_i=h_i(o)$ and let
\[
        s_{ij}=g+\sum_t\min\{h_i(t),h_j(t)\}-u_i-u_j
\]
be the slack of~\eqref{eq:pair}. The new pair inequality is equivalent to
\[
       \min\{a_i,a_j\}-s_{ij}\ \le\ w\ \le\
       \max\{a_i,a_j\}+s_{ij}.
\]
Indeed, the slack we use is the distance from $w$ to the interval
between $a_i$ and $a_j$.

We claim that the lower endpoint for any pair $(i,j)$ is at most
the upper endpoint for any pair $(i',j')$. This is clear unless
$\min\{a_i,a_j\}>\max\{a_{i'},a_{j'}\}$. In this case the chain
orders give $h_i\ge h_{i'}$ and $h_j\ge h_{j'}$ on \emph{every}
coordinate. On each coordinate the quantity
\[
 \min\{h_i,h_j\}+\min\{h_{i'},h_{j'}\}
       -\min\{h_i,h_{j'}\}-\min\{h_{i'},h_j\}
\]
is the length of the intersection of $[h_{i'},h_i]$ and
$[h_{j'},h_j]$. Keeping just the contribution at $o$ gives
\[
 s_{ij}+s_{i'j'}\ \ge\
 s_{ij'}+s_{i'j}+\min\{a_i,a_j\}-\max\{a_{i'},a_{j'}\}.
\]
Both cross slacks are nonnegative, proving the claim.

Choose the largest lower endpoint or zero, whichever is larger.
All upper endpoints are nonnegative and the two bottom rows give
$w\le g$. The top rows now have quota $g-w$. Continue until no
coordinate remains. The pair inequalities against the opposite top
row then imply that all residual quotas are nonpositive.
\end{proof}

\subsection{Why the pair inequalities suffice for our gains}

The step condition~\eqref{eq:step} compares $\Delta$ with $aW(t)$
at just one value $t=[T]_+$. To add the inequalities on opposite
arms we need to use complementary values of $t$. The following
observation allows us to move the point of comparison.

\begin{lemma}\label{lem:envelope}
On an edge in the first branch and for every $0\le t\le1$,
\begin{align}
    \Delta &\le aW(t)+[T-t]_+,\label{eq:env}\\
    G_e &\le A_e W(t)+[D_e-t]_+.\label{eq:raw}
\end{align}
In the other branch we have the same bounds with $Z$.
\end{lemma}
\begin{proof}
If $t\ge T$, use monotonicity in~\eqref{eq:step}. Suppose $t<T$
and $\Delta>T-t$, since otherwise~\eqref{eq:env} is immediate.
As $\eta\ge0$, we have
$Y(r+a,q)<t+\mu q<Y(r,q)$. By continuity there exists
$r'\in(r,r+a)$ with $Y(r',q)=t+\mu q$. Apply~\eqref{eq:step}
starting at $r'$ and ending at $r+a$. The batch has become smaller,
and so has its allowance $\min\{\mu(r+a-r'),P(q)\}$. Adding back
$Y(r,q)-Y(r',q)=T-t$ gives~\eqref{eq:env}. The case $a=0$ is
immediate. Finally use $a\le A_e$ and
$[T-t]_+\le[T-D_e]_++[D_e-t]_+$ in~\eqref{eq:gain}.
\end{proof}

\begin{proof}[Proof of Lemma~\ref{lem:shared}]
For each fresh piece, apply Lemma~\ref{lem:two} to the two chains
of heights $h_e$, with quotas $G_e/A_e$. Taking $t=0$ and $t=1$
in~\eqref{eq:raw} gives $G_e\le D_e$ and $G_e\le g A_e$,
respectively. These are precisely~\eqref{eq:one}.

Take edges $e,f$ on opposite arms and assume $A_e\ge A_f$ by
symmetry. Compare at $t=1-D_f$ on the first arm and at $D_f$ on
the second. By~\eqref{eq:comp} and~\eqref{eq:raw},
\begin{align*}
 \frac{G_e}{A_e}+\frac{G_f}{A_f}
   &\le W(1-D_f)+Z(D_f)+\frac{[D_e+D_f-1]_+}{A_e}\\
   &\le g+\frac{\Pr[M_e\cap M_f]}{A_e}
     =g+\sum_o\min\{h_e(o),h_f(o)\}.
\end{align*}
This is~\eqref{eq:pair}. The choice of comparison points puts the
entire overlap over the larger denominator.

Set $z_{io}=w_o/p_o$ for the allocation obtained for piece $i$.
This gives~\eqref{eq:quota}. In each old outcome take the union
of the old purchases and the set supplied by Lemma~\ref{lem:laminar}.
Inequality~\eqref{eq:clip} proves the required gains, and the first
inequality of~\eqref{eq:quota} bounds every marginal.
\end{proof}

\section{Scheduling the repairs}\label{sec:schedule}

Giving each retained arm of piece $i$ a repair of size $\mu\xi_i$
at activation pays the baseline $\mu d$ on every edge. If both arms
are retained, this uses the entire budget. How can we pay a bonus
on top of this? The point is that one arm may be much more useful
than the other. We make this precise by assigning prices to the
repairs.

Let $B_e(v)$ be the sum of the repair amounts assigned at $v$ to
options whose specified path contains $e$. There is no credit in $B$
for the other edges of a purchased piece. We use $R_e(v)$ as in
\eqref{eq:request}.

\begin{lemma}[Scheduling]\label{lem:schedule}
There is a split of each repair budget $2\mu\xi_i$ among the four
options of piece $i$ such that, for every edge $e$ and every stage $j$,
\begin{equation}\label{eq:suffix}
                  \sum_{v\ge j}\bigl(R_e(v)-B_e(v)\bigr)\le k .
\end{equation}
\end{lemma}

The two upper bounds in the definition of the bonus will play quite
different roles. First, $\eta_e(v)\le\mu A_e(v)$, so we can charge
it to the full arms born at $v$. Second, for fixed $v$ the bonuses
are dominated by a flow of value at most $k$ starting at $v$. Indeed,
send $P(q_e(v))$ on edges of the first branch and $Q(q_e(v))$ on the
other branch. The total leaving $v$ is at most $k$ by~\eqref{eq:budget}.
Elsewhere the outgoing amount is at most the incoming amount by
Lemma~\ref{lem:fork} and superadditivity. Here we use that nonnegative
superadditive functions are nondecreasing. We may end flow at any
vertex. Equivalently, the flow is a nonnegative combination of
downward paths from $v$ of total weight at most $k$.

\begin{proof}[Proof of Lemma~\ref{lem:schedule}]
Give each inequality~\eqref{eq:suffix} an arbitrary multiplier
$\lambda_{ej}\ge0$. Define the current and final prices by
\[
             p_e(v)=\sum_{j\le v}\lambda_{ej},
             \qquad \pi_e=\sum_j\lambda_{ej}.
\]
It suffices to find a split, possibly depending on $\lambda$, with
\begin{equation}\label{eq:prices}
       \sum_{e,v}p_e(v) R_e(v)
          \le k\sum_e\pi_e+\sum_{e,v}p_e(v) B_e(v) .
\end{equation}
In fact, the vectors of all suffix shortfalls attainable by splitting
the budgets form a compact convex set. If it did not intersect the box
of vectors bounded above by $k$ in every coordinate, a strict separating
hyperplane would give nonnegative multipliers violating~\eqref{eq:prices}
for every split. Nonnegativity follows since the box is unbounded below
in every coordinate.

\step{The price of the shorter branch}
Measure each tree edge $e$ by its final price $\pi_e$.
Let $H(v)$ be the maximum length of a downward path from $v$, allowing
the empty path. Put
\[
        J(v)=\sum_{e=vu\text{ leaving }v}(\pi_e+H(u))-H(v).
\]
At a fork, $J(v)$ is the smaller of the two branch lengths. Elsewhere
it is zero. Summing over the tree cancels the heights except at the root,
so
\begin{equation}\label{eq:heights}
            \sum_v J(v)=\sum_e\pi_e-H(\text{root})\le\sum_e\pi_e .
\end{equation}

\step{The first part of the price}
At stage $v$, measure edges below $v$ by their \emph{current} prices
$p_e(v)$. Color the first $J(v)$ units of length on every path from
$v$ green and the remainder orange. This is consistent on common
prefixes, and an edge may receive both colors (Figure~\ref{fig:price}).
The green part of the
bonuses at $v$ costs at most $kJ(v)$, by the flow interpretation above.
Hence the term $k\sum_e\pi_e$ in~\eqref{eq:prices} pays for all green
parts by~\eqref{eq:heights}.

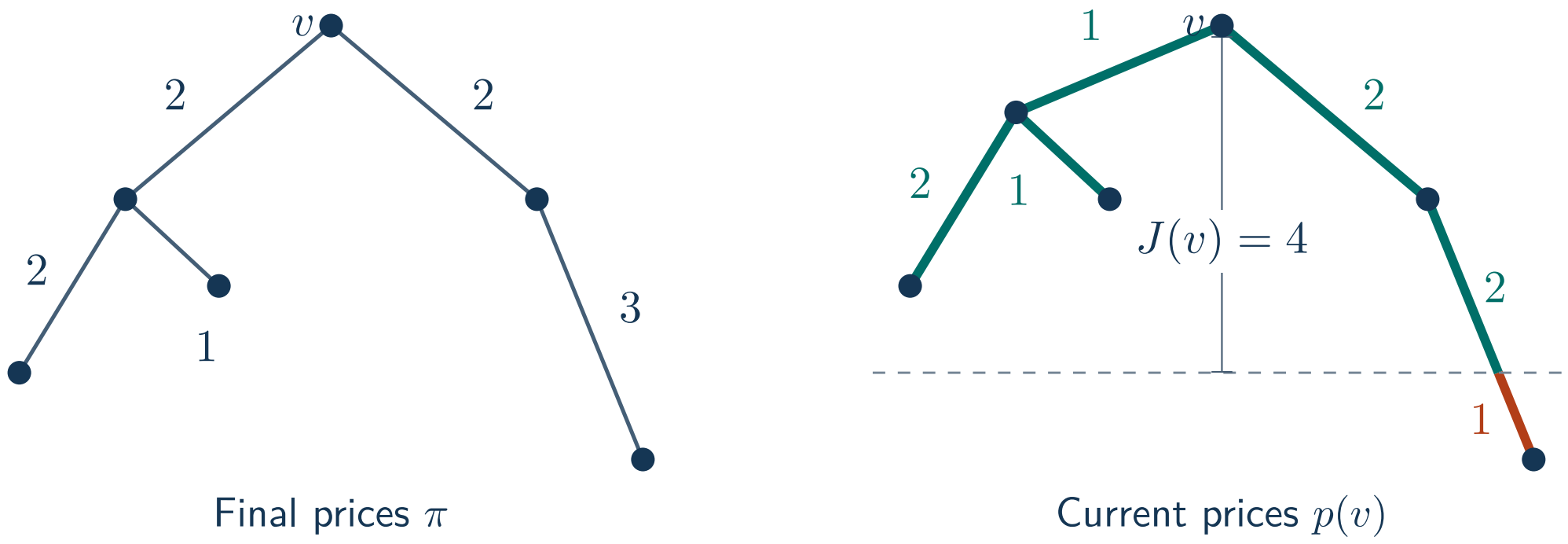
\begin{figure}[htbp]
\centering
\begin{tikzpicture}[x=1.05cm,y=.73cm]
\begin{scope}
\draw[tree] (0,3.8)--(-1.65,1.8)--(-2.5,-.2)
 (0,3.8)--(1.65,1.8)--(2.5,-1.2) (-1.65,1.8)--(-.9,.8);
\foreach \p in {(0,3.8),(-1.65,1.8),(-2.5,-.2),(-.9,.8),(1.65,1.8),(2.5,-1.2)}
 \node[pt] at \p {};
\node[left,navy] at (0,3.8) {$v$};
\foreach \x/\y/\s in {-1.25/3/2,-2.36/.98/2,-1/.1/1,1.22/3/2,2.4/.55/3}
 \node[navy] at (\x,\y) {$\s$};
\node[ftxt] at (0,-1.85) {Final prices $\pi$};
\end{scope}
\begin{scope}[xshift=7.5cm]
\draw[pilot] (0,3.8)--(-1.65,2.8)--(-2.5,.8)
 (0,3.8)--(1.65,1.8)--(2.2167,-.2) (-1.65,2.8)--(-.9,1.8);
\draw[delay] (2.2167,-.2)--(2.5,-1.2);
\draw[guide] (-2.8,-.2)--(2.8,-.2);
\draw[graytext,{Bar[width=5pt]}-{Bar[width=5pt]}] (0,3.68)--(0,-.2)
 node[pos=.61,fill=white,inner sep=2pt,text=navy] {$J(v)=4$};
\foreach \p in {(0,3.8),(-1.65,2.8),(-2.5,.8),(-.9,1.8),(1.65,1.8),(2.5,-1.2)}
 \node[pt] at \p {};
\node[left,navy] at (0,3.8) {$v$};
\node[sea] at (-1.05,3.8) {$1$};
\node[sea] at (-2.42,1.98) {$2$};
\node[sea] at (-1.63,1.9) {$1$};
\node[sea] at (1.22,3) {$2$};
\node[sea,right] at (1.97,.78) {$2$};
\node[ember,left] at (2.3,-.74) {$1$};
\node[ftxt] at (0,-1.85) {Current prices $p(v)$};
\end{scope}
\end{tikzpicture}
\caption{At final prices the two branches have lengths $4$ and $5$.
At the current stage the upper left edge costs only one. Measured from
$v$, the leftmost path now costs $3$ and the rightmost path costs $5$.
Only the last unit on the right is orange.}\label{fig:price}
\end{figure}

\step{What one piece can pay}
Consider a piece $i$ born at $v$. Let $F_1,F_2$ be the prices of its
two full arms at birth, and $U_1,U_2$ the prices of the retained
suffixes at their respective activations. An empty option has price
zero. Let $M=\max\{F_1,F_2,U_1,U_2\}$. We claim that
\begin{equation}\label{eq:piece}
 U_1+U_2+[F_1-J(v)]_+ +[F_2-J(v)]_+\le 2M .
\end{equation}
At least one arm, say the first, avoids a longest branch at $v$.
Both $F_1$ and $U_1$ are at most $J(v)$, since no current price
exceeds its final price. If $F_2\le J(v)$, there is nothing to show.
Otherwise $U_1+F_2-J(v)\le F_2$, which proves the claim.

The baseline costs exactly $\sum_i\mu\xi_i(U_1+U_2)$ with the arm
prices taken for the respective pieces. For the orange part of the
bonuses use $\eta_e(v)\le\mu A_e(v)$. Its cost is at most the sum,
over pieces, of $\mu\xi_i$ times the orange lengths of their full
arms at birth. These lengths are precisely the two positive parts
in~\eqref{eq:piece}. Spending all $2\mu\xi_i$ on a most profitable
option of each piece therefore pays for both the baseline and the
orange part. This proves~\eqref{eq:prices}.
\end{proof}

\section{Following the deficit of one edge}\label{sec:assembly}

We now have all the ingredients for the rounding theorem. Fix the
schedule of Lemma~\ref{lem:schedule} before making any purchases.
At each vertex make the shared purchase of Lemma~\ref{lem:shared},
using the current distribution. Next carry out the scheduled repairs
one at a time by Lemma~\ref{lem:repair}. The order among these repairs
does not matter. All pieces bought so far have been born, and every
scheduled path starts at the current vertex.

\begin{proof}[Proof of Theorem~\ref{thm:binary}]
Fix an edge $e$. Index the stages by $j=0,\ldots,N-1$. Write $D_j$
for its deficit just before stage $j$ and $T_j=Y(r,q)-\mu q$ for
its target at that time. The index $N$ refers to the end of the
execution. We omit the edge in the notation. At stage $j$ we have
\begin{align}
 D_{j+1}&\le [D_j-G_j(D_j)-B_j]_+,\qquad D_{j+1}\le D_j,
                                                        \label{eq:actual}\\
 T_{j+1}&=Y(r+a,q+d)-\mu(q+d)
                \ge T_j-\Delta_j-R_j .                 \label{eq:ideal}
\end{align}
The first inequality uses the fact that consecutive repairs of sizes
$b_1,b_2$ on the edge give a decrease of $b_1+b_2$ down to zero.
The target inequality follows from monotonicity in $q$.

Suppose that $D_N>0$. Then all deficits are positive, so we may
drop the outer positive part in~\eqref{eq:actual}. Subtracting
\eqref{eq:ideal} and using~\eqref{eq:gain}, the error
$\varepsilon_j=D_j-T_j$ satisfies
\[
 \varepsilon_{j+1}
 \le \varepsilon_j+\Delta_j-G_j(D_j)+R_j-B_j
 \le [\varepsilon_j]_+ +R_j-B_j .
\]
This explains why we required a bound on every suffix. A surplus of
repairs may put us below the target, but we cannot rely on keeping
the surplus through the next shared purchase.

Initially $D_0=T_0=1$, and $T_N=Y(1,1)-\mu\le-k$. Let $h$ be
the last index with $\varepsilon_h\le0$. It exists and $h<N$.
Telescoping from $h$ and applying~\eqref{eq:suffix} gives
\[
                 \varepsilon_N\le\sum_{j=h}^{N-1}(R_j-B_j)\le k .
\]
It follows that $D_N\le 0$, a contradiction.

Thus every edge has deficit zero. Since there are finitely many
edges, every positive-probability outcome is a cover. Piece $i$ was
bought with probability at most $g\xi_i$ at the shared purchase, and
its repairs increased this probability by at most $2\mu\xi_i$ in
total. Taking the union over the pieces of $\ell$ gives marginal at
most $(g+2\mu)x_\ell$. Discarding the auxiliary links completes
the proof.
\end{proof}

\section{Choosing the potential}\label{sec:scalar}

It remains to satisfy Definition~\ref{def:conditions}. The main
constraint is~\eqref{eq:step}. At $q=0$ the bonus vanishes. We would
like $Y$ to decrease rapidly while $W$ is large, but this leaves less
of the shared budget for the opposite branch. Later, when $q$ is
close to $r$, the argument of $W$ can be quite small. It is here
that we make use of the bonus.

\subsection{One potential for all activation masses}\label{sec:quartic}

We first give a choice in which both branches of every fork use the
same functions. In this case the bonus can be linear, and we can
use the same polynomial for all $q$.

\begin{proposition}\label{prop:quartic}
The parameters $g=0.7705$, $\mu=0.55475$, $k=0.04255$ and
\[
     Y(r,q)=f(r)=1-0.7699r+0.5982r^2-0.5284r^3+0.2123r^4
\]
are admissible. In particular, Theorem~\ref{thm:binary} gives a
factor of $47/25$.
\end{proposition}

\begin{proof}
Set $P(q)=Q(q)=kq$. We use $Z=W$ and $W(1-t)=g-W(t)$.
On $[0,1/2]$, $W$ is the minimum of the nine affine functions in
Table~\ref{tab:lines} in Appendix~\ref{app:quartic}. The slopes
are positive, $W(0)=0$ and $W(1/2)=g/2$. Hence $W$ is
nondecreasing and~\eqref{eq:comp} holds with equality.
The polynomial $f$ is convex, as is seen from its second derivative,
and $f'(1)<0$. Also $f(1)=0.5122=\mu-k$. Thus only~\eqref{eq:step}
needs a proof.

Put $D(r)=-f'(r)$, $z(r)=f(r)-\mu r$ and $V(t)=W([t]_+)$ for
$t\le1$. We claim that it suffices to check
\begin{align}
 D(r)&\le V(f(r)),                                      \label{eq:q0}\\
 D(r)&\le\mu+V(z(r)),                                   \label{eq:qrate}\\
 f(r)-f(u)&\le (u-r)V(z(r))+kr\qquad (r\le u\le1) .    \label{eq:qr}
\end{align}
All three tests are for $0\le r\le1$. For the term $\mu a$ of
the minimum, convexity and~\eqref{eq:qrate} give, with $u=r+a$,
\[
 f(r)-f(u)\le aD(r)\le a\bigl(\mu+V(f(r)-\mu q)\bigr).
\]

For the term $kq$, fix the target $u$ and the argument $t=f(r)-\mu q$.
Eliminating $q$, we have to prove that
\[
        (1-k/\mu) f(r)+rV(t)+(k/\mu)t-f(u)-uV(t)\le 0 .
\]
This expression is convex in $r$. The allowable sources $r\in[0,u]$
satisfy $f(r)-\mu r\le t\le f(r)$ and hence form an interval.
At its left endpoint we have $q=r$, so~\eqref{eq:qr} applies.
At the right endpoint either $r=u$, which is immediate, or $q=0$,
when~\eqref{eq:q0} and convexity suffice.

For~\eqref{eq:qrate}, if $r\le0.32$, then $z(r)\ge1/2$ and
$D(r)\le0.7699<\mu+g/2$. Otherwise $D(r)\le D(0.32)<\mu$.
For the two remaining tests we give the full rational calculation
in Appendix~\ref{app:quartic}. The useful observation is that replacing
$f(u)$ by a tangent makes the slack in~\eqref{eq:qr} affine in $u$.
Thus two endpoint tests handle all targets at once.
\end{proof}

\subsection{Allowing different rules at a fork}\label{sec:profiles}

There are two restrictions in Proposition~\ref{prop:quartic} that
we can remove. First, if the activation masses at a fork are $3/4$
and $1/4$, only one of the branches needs to accommodate values
$q>1/4$. We may take this into account when allocating the budget.
Second, as $q$ increases, we may move to a higher potential at no
cost in~\eqref{eq:ideal}. We use a small number of different
functions of $r$, one for each of a sequence of intervals of $q$.

\begin{proposition}\label{prop:compact}
The following parameters admit a potential satisfying
Definition~\ref{def:conditions}.
\[
       g=0.79553131,\qquad \mu=0.53222435,\qquad k=0.05390383 .
\]
\end{proposition}

We give the proof in the remainder of this section. All table
entries are integers in units of $1/C$, where $C=10^8$. The data
are in \leanfile{Taper/Data}{Taper/Data.lean} of the formal
proof~\cite{Lean}. We describe how to read them and give all the tests
needed to verify the proposition. In particular, we explain why the
finite tests cover all real values of $q,r,a$.

\topic{The potential}
Use the nine intervals whose endpoints are
\[
            \frac{1}{96}(0,3,6,9,12,18,24,36,48,96).
\]
At a common endpoint use the interval to its right, and at $1$ use
the last interval. For interval $i$, numbered from zero, $Y(r,q)$
is the polygonal function $f_i(r)$ given by row $\texttt{y}i$ on the
grid $j/576$, $0\le j\le576$. All interpolation between successive
knots is linear. We check that each row starts at one, is nonincreasing
and convex, and ends in $(0,\mu-k]$. We also check that successive
rows are ordered pointwise at the knots. This proves~\eqref{eq:end}
and the required monotonicity in $q$.

\topic{The branches}
Interchange the branches if necessary so that $m\ge n$. With
$x=\max\{m,1/2\}$ we have $m\le x$ and $n\le1-x$. Choose
$b\in\{0,\ldots,47\}$ with
\[
                \frac{48+b}{96}\le x\le\frac{49+b}{96}.
\]
A \emph{profile} consists of the four functions for this interval.
Use indices $2b$ and $2b+1$ for its first and second sides.
The rows labeled $\texttt{w}$ give $W$ and $Z$ on the grid $j/160$.
The rows labeled $\texttt{p}$ give $P$ and $Q$ on the grid $j/96$,
up to $(49+b)/96$ and $(48-b)/96$, respectively.
In each row, entry $j$ is the coefficient of $2^{40j}$ in the
base-$2^{40}$ expansion of its integer, divided by $C$.

At the knots we check that $W,Z$ are nondecreasing from zero to
$g$ and that $W(t)+Z(1-t)=g$. For $P,Q$ we check nonnegativity,
the value zero at zero and superadditivity at every pair of knots
whose sum is in the domain. This suffices since
$P(s+t)-P(s)-P(t)$ is affine on each triangle obtained by cutting a
grid square along the diagonal of constant $s+t$. The same argument
applies to $Q$. Finally we check $P(x)+Q(1-x)\le k$ at both ends
of the interval for $x$. Interpolation and monotonicity give
\eqref{eq:budget}.

For example, the profile $b=24$ has the following values.
\[
\begin{array}{c|ccc}
 x&P(x)&Q(1-x)&P(x)+Q(1-x)\\ \hline
 72/96&0.04621639&0.00758578&0.05380217\\
 73/96&0.04683708&0.00696508&0.05380216
\end{array}
\]
Taking the maximum of each column of bonuses separately would
give $0.05442286>k$. The two maxima cannot occur together.

\subsection{From one step to a finite test}\label{sec:finite}

Fix a row $f=f_i$ and a side $(W,P)$ of a profile. Intersect the
closed activation interval of the row with the domain of $P$, skipping
empty intersections. Write $V(t)=W([t]_+)$ for $t\le1$ and $u=r+a$.
We need the bound
\begin{equation}\label{eq:two-tests}
  f(r)-f(u)\le (u-r)V(f(r)-\mu q)+\min\{\mu(u-r),P(q)\}
                   \quad(q\le r\le u\le1).
\end{equation}

\topic{The rate bound}
Let $D$ be the negative slope of a cell of $f$ and $z$ its right
endpoint. For $r$ in this cell, $f(r)-f(u)\le D(u-r)$ by convexity.
We check at every cell that either $D\le\mu$ or both
\[
             D\le\mu+0.3,\qquad f(z)-\mu z\ge 1/2 .
\]
Since every side satisfies $V(1/2)\ge0.3$ and $q\le r\le z$, this
proves the bound with $\mu(u-r)$. For the first row we check in
addition that $D\le V(f(z))$ for every cell and side. This proves
the bound at $q=0$ with bonus zero.

\topic{One inequality for many sources}
For a threshold $s\le1$, a rate $v\ge0$ and a bonus $p\ge0$, let
$\good(s,v,p)$ mean that
\begin{equation}\label{eq:good}
    f(r)-f(u)\le (u-r)v+p
           \qquad\text{whenever }0\le r\le u\le1,\quad f(r)\le s .
\end{equation}
For the second part of~\eqref{eq:two-tests}, putting
$t=f(r)-\mu q$, it suffices to show
\begin{equation}\label{eq:boundary}
      \good(t+\mu q,V(t),P(q))\qquad\text{for }t\le f(q)-\mu q.
\end{equation}
At $q=0$ this follows from the first-row check, since $f(r)\le t$
implies $V(f(r))\le V(t)$. A threshold below $f(1)$ gives an empty
set of sources.

\begin{lemma}\label{lem:mix}
For fixed $s$ the set of pairs $(v,p)$ satisfying $\good(s,v,p)$
is convex. For fixed $v$ the set of pairs $(s,p)$ satisfying it is
also convex.
\end{lemma}
\begin{proof}
The first assertion follows from linearity. For the second, take a
convex combination $(s,p)$ of $(s_0,p_0)$ and $(s_1,p_1)$ and fix $u$.
For $i=0,1$ choose $x_i\in[0,u]$ with
$f(x_i)=\max\{s_i,f(u)\}$. This is possible since $f(0)=1$.
If $s_i<f(u)$ take $x_i=u$. In either case
\[
             f(x_i)+v x_i\le f(u)+vu+p_i .
\]
Let $x$ be the same convex combination of $x_0,x_1$. Averaging gives
$s+vx\le f(u)+vu+p$, and by convexity also
$f(x)+vx\le f(u)+vu+p$. If $r\le x$ and $f(r)\le s$, the first
bound suffices. For $x\le r\le u$, use convexity of $f(r)+vr$
between $x$ and $u$ and $p\ge0$.
\end{proof}

\question{Which boundaries suffice?}
Take an interval $[\alpha,\beta]$ between consecutive activation
knots $j/96$ in the restricted row. The graph of $f(q)-\mu q$ lies
below its chord. Check~\eqref{eq:boundary} on the two verticals
at $\alpha,\beta$ up to the graph, and along the chord. Indeed, at
fixed $t$ a horizontal segment below the chord has its endpoints on
these boundaries. Along this segment $V(t)$ stays fixed, and both
$t+\mu q$ and $P(q)$ vary affinely. Apply Lemma~\ref{lem:mix}.
For a singleton interval we only need the one vertical.

\begin{figure}[htbp]
\centering
\begin{tikzpicture}[x=1.05cm,y=.81cm]
\draw[tree,-{Stealth}] (-.4,0)--(5.8,0) node[below] {$q$};
\draw[tree,-{Stealth}] (0,-.2)--(0,4.45) node[left] {$t$};
\path[fill=sea!7] (.7,.04)--(.7,3.8)--(5,1.3)--(5,.04)--cycle;
\draw[pilot] (.7,.04)--(.7,3.8) (5,.04)--(5,1.3);
\draw[delay] (.7,3.8)--(5,1.3);
\draw[tree] (.7,3.8) ..controls (1.68,1.95) and (3.15,1.55).. (5,1.3);
\draw[guide] (0,2.4) node[left,navy] {$t_0$}--(3.108,2.4);
\draw[navy,thick] (.7,2.4)--(3.108,2.4);
\foreach \x in {.7,3.108} \node[pt] at (\x,2.4) {};
\node[below] at (.7,0) {$\alpha$}; \node[below] at (5,0) {$\beta$};
\node[ember] at (3.6,3.25) {chord};
\node[navy] at (2.65,.91) {$f(q)-\mu q$};
\begin{scope}[xshift=8cm]
\draw[tree,-{Stealth}] (-.35,0)--(5.2,0) node[below] {$s$};
\draw[tree,-{Stealth}] (0,-.2)--(0,4.45) node[left] {$v$};
\draw[guide] (.8,.85) rectangle (4.2,3.45);
\draw[tree] (.8,.85)--(4.2,3.45);
\foreach \x/\y/\s/\c in {.8/.85/00/sea,4.2/3.45/11/sea,.8/3.45/01/ember,4.2/.85/10/ember}{
  \node[pt,fill=\c] at (\x,\y) {};
  \node[above=2pt,text=\c] at (\x,\y) {$p_{\s}$};}
\node[pt] at (2.16,1.89) {};
\draw[guide] (.8,1.89)--(4.2,1.89);
\end{scope}
\end{tikzpicture}
\caption{Left, a horizontal segment ends on the left vertical and
the chord. Right, when threshold and rate both vary, interpolation
uses the two mixed corners as well as the endpoints. The drawings
are schematic.}\label{fig:mix}
\end{figure}
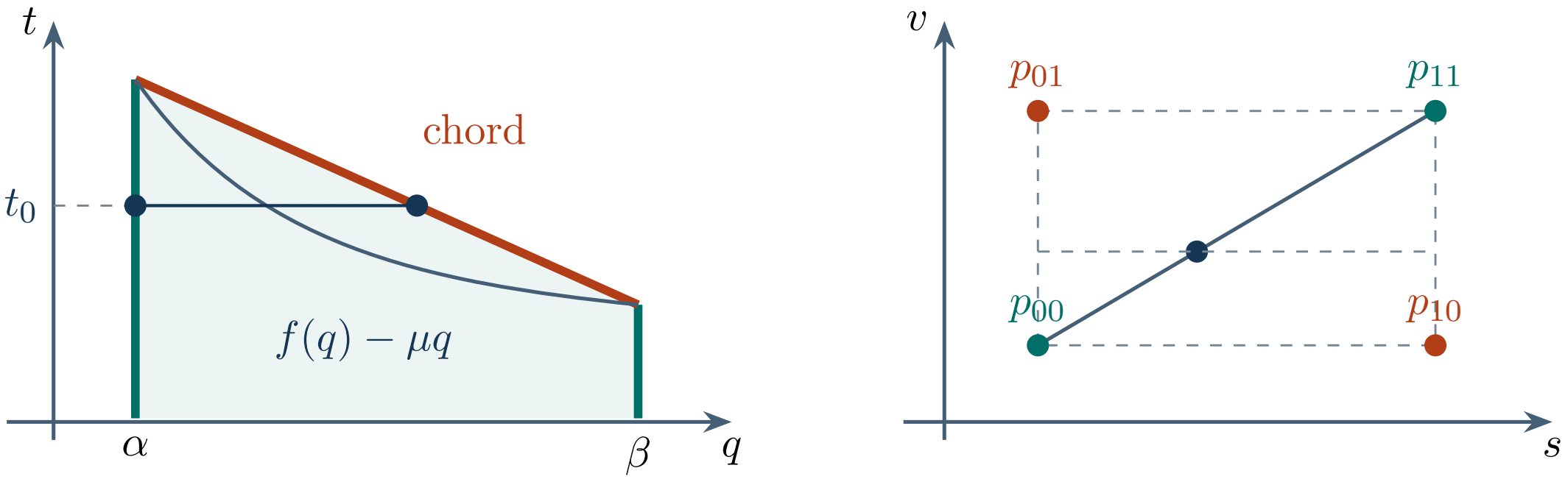

\topic{Interpolating on a boundary}
Subdivide at $t=0$ and at the knots $j/160$ of $W$. On each segment
the threshold, rate and bonus vary affinely (Figure~\ref{fig:mix}).
Write $(s_i,v_i,p_i)$ for the two endpoints, $i=0,1$. Find nonnegative
numbers $p_{ij}$ satisfying $\good(s_i,v_j,p_{ij})$ for $i,j=0,1$.
We check
\begin{equation}\label{eq:cross}
     p_{00}\le p_0,\qquad p_{11}\le p_1,\qquad
     p_{01}+p_{10}\le p_0+p_1 .
\end{equation}
For a fraction $\theta$ of the way along the segment, interpolate
first in the rate and then in the threshold. Lemma~\ref{lem:mix}
gives a sufficient bonus of
\[
 (1-\theta)^2p_{00}+\theta(1-\theta)(p_{01}+p_{10})+\theta^2p_{11}
             \le (1-\theta)p_0+\theta p_1 .
\]
Thus checking the two endpoints alone would miss a mixed term.

\topic{Computing the four numbers}
For a pair $(s,v)$ choose a knot $z$ minimizing $F(y)=f(y)+vy$.
It suffices to compare the slopes adjacent to $z$. If $s\le f(z)$,
take $p=0$. Otherwise choose $x$ with $f(x)\le s$ and take
\begin{equation}\label{eq:fee}
                     p=[s+vx-F(z)]_+ .
\end{equation}
For the first case set $x=z$. In both cases
$s+vx\le F(z)+p$ and $F(x)\le F(z)+p$. If $r\le x$ and
$f(r)\le s$, then $F(r)\le s+vx\le F(u)+p$. If $x\le r\le u$,
convexity of $F$ gives the same conclusion. This proves
$\good(s,v,p)$ for all targets at once.

\topic{The finite calculation}
Start a vertical at threshold $f(1)-1/C$ and stop at $f(q)$.
The rest of the vertical is vacuous. Use the rate test above instead
of the vertical at $q=0$. At each endpoint of a subdivided
segment round $s$ up and $v,p$ down to multiples of $1/C$. These
changes only strengthen the tests. In~\eqref{eq:fee} we may take
the first multiple of $1/(576C)$ at which $f(x)\le s$. All remaining
comparisons can be done with integers by multiplying by $576C^2$.

\begin{center}
\begin{tabular}{lrr}
\toprule
Boundary & Segments before subdivision & After subdivision\\
\midrule
Vertical & $5\,276$ & $272\,777$\\
Chord    & $4\,656$ & $13\,318$\\
\bottomrule
\end{tabular}
\end{center}
All inequalities~\eqref{eq:cross} hold. There are eight singleton
domains, included in the vertical tests. The proof in
\leanfile{Taper/Result}{Taper/Result.lean} checks the data and the
supporting positions in the Lean kernel. The positions can also be
recovered by binary search using the monotone ordinates and slopes.
This finishes the proof of Proposition~\ref{prop:compact}.

\begin{proof}[Proof of Theorem~\ref{thm:main}]
Apply Theorem~\ref{thm:binary} with Proposition~\ref{prop:compact}.
The factor is $(79553131+2\cdot53222435)/10^8=\roundfactor$.
\end{proof}

\section{The algorithm and its running time}\label{sec:time}

The proof of Theorem~\ref{thm:main} produces a distribution by
successively refining outcomes. Two issues arise if we want to carry
out this construction in polynomial time. The number of outcomes
may grow exponentially. Even if we keep few outcomes, conditioning
on each of them may cause the bit lengths of the probabilities to grow
exponentially. We address the two issues separately.

\subsection{Computing the purchases}

We first describe the algorithm given a feasible rational vector $x$.
Let $E',L'$ denote the edges and links after binary expansion, let $s$
be the number of pieces and put $h=|E'|$. By Lemma~\ref{lem:keep},
$s\le |L'|+h$. We use the data of Proposition~\ref{prop:compact}
throughout.

\topic{Preprocessing}
Compute the paths, births, pieces and activations. All counts are
sums of piece masses. At each nonleaf choose a child edge
with largest $q_e(v)$, breaking ties in edge order. Use the first
applicable profile of Section~\ref{sec:profiles}. Compute the requests
$R_e(v)$ and the two values $Y(r,q),Y(r+a,q)$ needed at each stage.
Find the repair schedule by solving the system consisting of the
budget equalities, nonnegativity and~\eqref{eq:suffix}. This is a
linear program with four variables per piece and one suffix
inequality per edge and stage. Lemma~\ref{lem:schedule} proves
feasibility.

\topic{A linear program for one visit}
Compute the deficits $D_e$ and the gains $G_e$ on the current
support. We could find the offers for every piece individually.
There is a useful alternative that avoids dividing by the full fresh
mass. Use variables $y_{oi}\ge0$ for the \emph{unconditional} mass
assigned to fresh piece $i$ in outcome $o$. Solve
\begin{equation}\label{eq:joint}
 \sum_o y_{oi}\le g\xi_i\quad(i\in I),\qquad
 \sum_{o\in M_e}\left[p_o-\sum_{i\in I_e}y_{oi}\right]_+
                       \le D_e-G_e\quad(e\in E').
\end{equation}
Use a nonnegative variable for each positive part and require
it to dominate its argument. This is feasible by~\eqref{eq:quota}
and~\eqref{eq:clip}, taking $y_{oi}=p_o\xi_i z_{io}$. Conversely,
given a solution, apply Lemma~\ref{lem:laminar} with conditional
offers $y_{oi}/p_o$. The contribution of a missing outcome to the
new deficit is at most the corresponding positive part. Hence every
solution of~\eqref{eq:joint} gives the promised gains.

\topic{Keeping the support small}
For each old outcome we need at most $1+|I|+h$ integral covers in
Lemma~\ref{lem:laminar}, as we detail below. Each subsequent repair
adds at most one outcome. After all repairs at this stage, associate
with an outcome the zero-one vector consisting of
\[
  \bigl(1,\ (\mathbf 1_{\{i\ {\rm bought}\}})_{i=1}^s,\
                (\mathbf 1_{\{e\ {\rm missing}\}})_{e\in E'}\bigr).
\]
Preserve its expectation and reduce the support to at most $1+s+h$
outcomes by eliminating linear dependencies. Specifically, move the
probabilities along a nonzero dependence until one of them becomes
zero. The first coordinate ensures that both signs occur. Repeat as
long as necessary.

Why can we discard the correlations among the missing events?
The proof of Lemma~\ref{lem:shared} applies to \emph{every} incoming
distribution on the allowed pieces. It only uses the current deficits
to specify the gains. The compression keeps the deficits and the
marginals, and uses a subset of the current outcomes. Thus it preserves
all the properties needed for the next visit.

\subsection{The bit lengths of the probabilities}\label{sec:bits}

Let $d_0$ clear the denominators of the input vector, for instance by
taking their product. It also clears the piece masses. Since the
ordinates have denominator $C$, the integer $Cd_0$ clears all
potential values and repair requests. Indeed, on a grid of spacing
$1/M$ the interpolation weights for an argument $z$ in cell $j$
are $Mz-j$ and $1-(Mz-j)$, both multiples of $1/d_0$.
A basic feasible schedule has a common denominator of polynomial bit
length, by the determinant bound for a zero-one matrix with signs.
Fix a common multiple of these denominators and $Cd_0$ of polynomial
bit length.

At each visit let $d$ be the product of this fixed integer and the
previous common denominator of the probabilities, initially one. Write $p_o=a_o/d$ for each positive outcome.
Then $d$ clears all right-hand sides in~\eqref{eq:joint}, since
taking sums, differences and positive parts introduces no new
denominators here. A basic feasible solution has common denominator
$dH$, where $H$ is the absolute determinant of a nonsingular basis
matrix. Its bit length is polynomial in the dimensions alone, since
all coefficients belong to $\{0,1,-1\}$. In outcome $o$, the
conditional offers therefore have common denominator $a_o H$.

\begin{lemma}\label{lem:localbits}
Put $b=1+|I|+h$. If the conditional offers have common denominator
$D$, the distribution of Lemma~\ref{lem:laminar} can be computed
in polynomial time with at most $b$ outcomes and common denominator
$Dt$ for some integer $1\le t\le 2^{b^2}$.
\end{lemma}
\begin{proof}
The fractional cover including the private columns has denominator
$D$. Homogenize its box and covering constraints, writing the point
as $(1,y)$. In the resulting cone a point $(\tau,z)$ satisfies
$\tau\ge0$, $0\le z\le\tau\mathbf 1$ and each row has load at least $\tau$.

At a nonzero residual point choose an integral vertex $w$ in the
smallest face of the cover polytope containing $z/\tau$. This can be
done by imposing the tight constraints as equalities and finding a
vertex by linear programming. Subtract the largest multiple of
$(1,w)$ that leaves the residual point in the cone. Every previously
tight inequality stays tight. Unless the residual vanishes, a new
inequality becomes tight and the face dimension drops. Thus there are
at most $b$ steps. The first coordinate shows that the subtracted
coefficients sum to one.

If the current denominator is $D'$, the limiting multiple is of the
form $a/(D' B)$, where $a$ is an integer and $B$ is the positive
slack of a limiting homogeneous inequality at $(1,w)$. Since $w$
is integral and in the unit box, $1\le B\le b$. Thus a common
denominator for the coefficients so far and the residual is multiplied
by at most $b$ per step. Finally $b^b\le2^{b^2}$.
\end{proof}

The important cancellation occurs when we replace each old outcome
by its children. By Lemma~\ref{lem:localbits} a child's unconditional
probability has the form
\[
                \frac{a_o}{d}\cdot\frac{z}{a_o H t_o}
                          =\frac{z}{dH t_o}.
\]
Thus $dH\prod_o t_o$ clears \emph{all} new probabilities. The
inherited denominator $d$ occurs only once. The scheduled repairs
preserve this common denominator. For compression, use an integer
dependence on a minimally dependent subset of the statistic vectors.
Its entries have polynomial bit length by the minor formula. When
we move until a probability vanishes, the common denominator need
only be multiplied by the absolute value of one nonzero entry.

There are polynomially many parents and children at each visit,
and polynomially many repairs and eliminations. Consequently a
visit \emph{adds} only polynomially many bits to the length of the
common denominator. There are polynomially many visits. This proves
the polynomial bit bound for rounding, including the construction
of the distribution. All choices can be made deterministically.

\begin{proof}[Proof of Theorem~\ref{thm:time}]
If some tree edge is covered by no link then both the instance
and \Cut\ are infeasible. Otherwise taking all links is feasible.
Compute an exact rational optimum of \Cut\ on the original instance.
For completeness, write $A$ for its path incidence matrix and $c'$
for the costs after clearing denominators. One can find an optimum
by solving the single feasibility system
\[
  0\le x\le\mathbf 1,\qquad Ax\ge\mathbf 1,\qquad
  z\ge0,\qquad A^\top z\le c',\qquad
  (c')^\top x=\mathbf 1^\top z .
\]
Here $z$ is dual to the covering LP without the upper bounds.
Truncating a primal solution at one preserves feasibility and cannot
increase its cost. Hence strong duality gives a solution, and a
rational basic solution has polynomial bit length.

Apply the rounder to $x$, merge the pieces of each link and choose a
cheapest augmentation in the support. Discard the auxiliary links,
which have cost zero. The resulting augmentation has cost at most
$\roundfactor\,c^\top x$ by Theorem~\ref{thm:main} and the preceding
construction. Optimality of $x$ gives the bound against every
feasible real solution.
\end{proof}

\section{How far can this argument go?}\label{sec:limits}

A natural first attempt at simplifying our proof is to give each arm
its baseline repair at activation and do away with the bonuses. The
next result shows why we did not succeed with this approach. It also
limits the improvement one can hope for by choosing a more elaborate
potential.

\begin{theorem}\label{thm:barrier}
Every admissible choice in Definition~\ref{def:conditions} satisfies
\[
  2-(g+2\mu)\le \frac{g}{n}+(n-3)k
                  \qquad(n=1,2,\ldots),\qquad
  g+2\mu>\frac74 .
\]
\end{theorem}

For $k=0$ the first inequality gives $g+2\mu\ge2$ by letting
$n$ tend to infinity. The strict bound allows the potential to depend on
the activation mass and the two branches to use different functions.
It concerns only the sufficient conditions of Definition~\ref{def:conditions}.
Whether the integrality gap of \Cut\ equals $3/2$ remains open.

We give the proof in Appendix~\ref{app:barrier}. For the first bound,
consider an edge for which all previously born mass has activated,
so $q=r$. Compare its target with $1-r$. A fork with masses $r$
and $1-r$ lets us add two such comparisons. Summing over a uniform
grid makes the changes in the targets telescope. For the strict bound
we use a different consequence of the same conditions. At the fork
with masses $1$ and $0$, the first branch must be able to finish even
when all earlier mass has activated. What this costs in shared
purchases limits how fast the potential can decrease on the other
branch, where there are no bonuses at all.

\section{The formal proof}\label{sec:lean}

We provide the proofs~\cite{Lean} on
\href{https://github.com/Alimi-Moemke-Research/wtap-lean/releases/tag/v1.0.0}{GitHub (v1.0.0)},
on \href{https://doi.org/10.5281/zenodo.25520839}{Zenodo
(\mbox{10.5281/zenodo.25520839})} and in the
\href{https://palomar-registry.org/entry.html?id=PALOMAR-2026-12-22-000049&version=1}{Palomar registry
(PALOMAR-2026-12-22-000049, version 1)}.
The statements in \leanfile{Challenge}{Challenge.lean} use cuts of the
original undirected tree. In particular, feasibility refers to cuts
obtained by removing a single tree edge, and an augmentation must
preserve connectivity after the deletion of a tree edge or a chosen
link. All declarations below are in the namespace
\texttt{TreeAugmentation} in \leanfile{Solution}{Solution.lean}.

\begin{center}\small
\begin{tabular}{@{}ll@{}}
\toprule
Result & Lean declaration\\
\midrule
Theorem~\ref{thm:main} and Corollary~\ref{cor:gap}
  & \texttt{compact\_rounding}, \texttt{compact\_gap}\\
Theorem~\ref{thm:time} & \texttt{weighted\_tree\_augmentation}\\
Rounding a supplied rational solution & \texttt{binary\_rounder}\\
Definition~\ref{def:conditions} and Theorem~\ref{thm:binary}
  & \texttt{Conditions}, \texttt{binary\_rounding}\\
The $47/25$ bound & \texttt{analytic\_rounding}, \texttt{analytic\_gap}\\
Strict inequality in Theorem~\ref{thm:barrier} & \texttt{strict\_barrier}\\
Separate quadratic test for arbitrary tables
  & \texttt{table\_rounding}, \texttt{table\_gap}\\
\bottomrule
\end{tabular}
\end{center}

\topic{The rounding proof}
The general theorem combines \corefile{RealTrim},
\corefile{TwoChains}, \corefile{BinaryOffers} and
\corefile{RealPrices} in \corefile{BinarySliced}. In
Lemma~\ref{lem:laminar} we used the Ghouila-Houri criterion.
The formal proof in \corefile{BinaryApex} uses the same alternating
signs to derive the odd-cut inequalities from the covering constraints.
It then invokes an integrality result for links with a common highest
vertex (cf.~\cite{FGKS}). The signed degree argument in
\corefile{RealIntegral} proves the special case of the bidirected
matching theorem of Edmonds and Johnson~\cite{EJ} needed here.
The first inequality of Theorem~\ref{thm:barrier} is proved in
\corefile{BinaryObstruction} as \texttt{bonus\_bound}.
The fixed data for $\roundfactor$ are verified by the convexity
argument in Section~\ref{sec:finite}. The last two declarations in
the table establish a separate implication for any table accepted by
a quadratic test. Neither Theorem~\ref{thm:main} nor
Theorem~\ref{thm:time} assumes that a table is supplied or accepted.

\topic{The machine statements}
Each of the two algorithms is realized by a fixed deterministic
multitape Turing machine. The input lists the numbers of vertices,
edges and links in unary, the endpoints as binary indices and each
nonnegative rational label as a numerator and a denominator in
length-prefixed binary fields. The rounder reads a rational feasible
vector followed by the costs and returns a mask of the original links.
The full algorithm reads only the instance with its costs. It returns
a failure bit or a success bit followed by such a mask. For each
machine there are constants $c,d$ bounding time and work space by
$c(N+1)^d$ on every bit string of length $N$, including cleanup of
the work tapes. Correctness is stated on the specified encodings.

For the machine implementation, \leanfile{Run/ExpandTree}{Run/ExpandTree}
reserves a position for each original tree edge in every chain.
This gives $|V|(|E|+1)$ vertices and simplifies indexing.
The file \leanfile{Run/OptimizeCore}{Run/OptimizeCore} combines
the optimizer and the rounder. The files \corefile{CutLP} and
\corefile{CutLPOptimize} give the primal and dual system with equal
objectives and its exact solution. The formalization includes the
linear programming routines for feasibility by projection and
rescaling and for exact solution recovery. For strict feasibility,
\corefile{RescaleCore} uses a perceptron update within a
projection and rescaling algorithm (cf.~Chubanov~\cite{Chub}
and Pe\~na and Soheili~\cite{PS}). The bound on denominators is in
\leanfile{Run/BatchGrid}{Run/BatchGrid}. The machine uses the
polynomial-size distribution internally and outputs one augmentation.
We make no claim of strong polynomiality.

\topic{Verification}
The release pins Lean~4.37.0~\cite{LeanSystem} and the dependency
revisions. We use mathlib~\cite{Mathlib} and
\href{https://github.com/cslib-community/cslib-frontier/tree/f18cfe4f675c142f9502e3cc33191ad2d4212ee0}{CSLib Frontier}.
The machine statements use the definition of tidy computation in
\href{https://github.com/leanprover/cslib/blob/563b555c8d96cd552e9943adf7bf560801c12603/Cslib/Computability/Machines/Turing/MultiTape/Plumbing/Tidy/Defs.lean}{CSLib}. Running
\texttt{lake build Solution Challenge} at the repository root builds
the proof and the comparison statements. The ten placeholders in \texttt{Challenge.lean} serve only
to specify the statements for comparison. The proofs in
\texttt{Solution.lean} use only \texttt{propext},
\texttt{Classical.choice} and \texttt{Quot.sound}. In particular
the numerical verification uses kernel-checked integer calculations.

\topic{Acknowledgments}
Jaros\l aw Byrka was supported by Polish National Science Centre
grant 2020/39/B/ST6/01641. We thank Fabrizio Grandoni and Nathan
Klein for valuable discussions that initiated our interest in the
Cut LP for WTAP.

\topic{Use of AI}
We made extensive use of OpenAI's ChatGPT throughout this research. 
ChatGPT's contributions included the discovery of key ideas underlying the rounding algorithm and its analysis,
the development and simplification of the proofs, and the search for the numerical certificates.
ChatGPT also generated our Lean~4 formalization~\cite{Lean}, and helped us draft and
revise the manuscript. The authors directed the research and take full responsibility for the
content of this paper.

\begingroup
\interlinepenalty=10000
\bibliographystyle{alpha}
\bibliography{refs-arxiv}
\endgroup

\appendix

\section{The calculation for the quartic potential}\label{app:quartic}

Here we give the data and the arithmetic for~\eqref{eq:q0}
and~\eqref{eq:qr}. This makes the proof of the bound $47/25$
independent of the larger table. We use $f,D,z$ from
Section~\ref{sec:quartic}. All integers specifying endpoints, slopes,
intercepts and tangent positions in this appendix are in millionths.

\topic{The nine lines}
Let $L_i(t)=(m_it+b_i)/10^6$ with $m_i,b_i$ as in
Table~\ref{tab:lines}. Write $L_i^*(t)=g-L_i(1-t)$.
For $0\le t\le 1/2$ we have $W(t)=\min_i L_i(t)$, and for
$1/2\le t\le1$ we have $W(t)=\max_i L_i^*(t)$.

\begin{table}[htbp]
\centering\small
\begin{tabular}{@{}rrrrrrr@{}}
\toprule
$i$&$m_i$&$b_i$&First stop&Second stop&\multicolumn{2}{c@{}}{Tangent positions}\\
\midrule
1&1354597&     0&808400&---   &436043&1000000\\
2&1094566& 35104&778900&---   &436043&1000000\\
3& 936088& 62045&753800&812700&436043&1000000\\
4& 785170& 90720&707800&744000&436043&1000000\\
5& 631011&124635&684800&734800&596048&1000000\\
6& 591261&134374&678200&740400&644191&1000000\\
7& 475815&165544&641600&---   &760067&1000000\\
8& 403309&189108&573600&674300&805984&953036\\
9& 348180&211160&481500&563100&824069&871853\\
\bottomrule
\end{tabular}
\caption{The lower envelope and the first pair of tangent positions
for each line. All rows start at $436043$ and end at $1000000$.
The text gives the remaining tangent positions.}\label{tab:lines}
\end{table}

\topic{The derivative test}
Since $f(1)>1/2$, we can use a reflected line throughout
\eqref{eq:q0}. Subdivide $[0,1]$ at $0.2131$, $0.2660$, $0.3068$
and $0.4043$. On the five intervals, in order, check the
nonnegativity of
\[
           L_i^*(f(r))-D(r)\qquad\text{for }i=1,2,3,4,7,
\]
using one line on each interval.

\topic{The equal-mass test}
The decreasing function $z$ satisfies
$z(0.436043)>1/2>z(0.436044)$. When $z(r)\ge1/2$ we may use
any one reflected line. When $z(r)\le1/2$ we check all nine lines
$L_i$. If $z(r)<0$, their minimum at $z(r)$ is at most zero, so
this still suffices for $W([z(r)]_+)$.

For an interval of sources and a line $L$ let $\tau$ vary affinely
between the specified tangent positions as $r$ runs across the
interval. The tangent at $\tau$ gives a lower bound on $f(u)$.
The resulting inequality is affine in $u$, so it suffices to check
\begin{equation}\label{eq:tangent}
 f(\tau)-f(r)+kr-(u-\tau)D(\tau)+(u-r)L(z(r))\ge0
                  \qquad\text{at }u=r\text{ and }u=1 .
\end{equation}

\begin{table}[htbp]
\centering\small
\begin{tabular}{@{}rrrr@{\qquad\qquad}rrrr@{}}
\toprule
$i$ & Stop & $\tau_{\rm left}$ & $\tau_{\rm right}$
& $i$ & Stop & $\tau_{\rm left}$ & $\tau_{\rm right}$\\
\midrule
1&129700&0&262117      &7&294100&451433&603493\\
4&179400&258433&357244 &8&355200&595022&717507\\
5&208200&356761&415840 &9&427300&713867&813859\\
6&225400&414691&452935 &9&436044&813859&824070\\
\bottomrule
\end{tabular}
\caption{Intervals for $L_i^*$ in~\eqref{eq:tangent}. Start at
zero and read down the left half, then down the right half. Each
stop is the start of the next interval.}\label{tab:upper}
\end{table}

For the upper half use Table~\ref{tab:upper}. For the lower half
use the subdivision for each $L_i$ in Table~\ref{tab:lines}. For
$i\le7$, after the first stop take $\tau=1$ throughout the remaining
intervals. For $i=8$ continue from $953036$ to $1000000$ at the
second stop and stay there. For $i=9$ continue from $871853$ to
$940814$ at the second stop, then to $1000000$ at the end.

\topic{Checking signs}
Map each source interval affinely to $[0,1]$ with parameter $x$.
There are five derivative tests and $2(8+24)$ tests
in~\eqref{eq:tangent}. Each left side is a polynomial
$A(x)=\sum_{j=0}^5 a_j x^j$ of degree at most five. In all 69 cases
we obtain the following inequalities.
\[
      \sum_{j=0}^i \binom{5-j}{i-j} a_j\ge0
                   \qquad(0\le i\le5).
\]
Indeed, these are the coefficients in the basis $x^i(1-x)^{5-i}$,
as one sees by multiplying $x^j$ by $(x+(1-x))^{5-j}$. For
reproduction, substitute $r=r_0+(r_1-r_0)x$ and
$\tau=\tau_0+(\tau_1-\tau_0)x$ in the displayed tests and collect
powers of $x$. Equivalently, evaluating at $x=0,1/5,\ldots,1$
determines these six coefficients by interpolation. The formal proof
uses the latter calculation with denominators cleared, in
\leanfile{Quintic}{Quintic} and \leanfile{QuarticData}{QuarticData}.

\section{A limitation of the scalar conditions}\label{app:barrier}

We prove Theorem~\ref{thm:barrier}. We use only
Definition~\ref{def:conditions} and its consequence~\eqref{eq:env}.
The proof of~\eqref{eq:env} applies to any admissible parameters,
independently of the tree. In particular we do not assume that $Y$
is monotone in $r$ or continuous in $q$.

\subsection{The cost of dispensing with the bonus}

Compare a state in which all previous mass has activated with the
line $1-r$. Define
\[
       E(r)=Y(r,r)-\mu r-(1-r),\qquad H(r)=\min\{E(r),0\}.
\]
Thus $H(0)=0$ and $H(1)\le-k$. Take a side with capacity $r$,
functions $W,P$ and $0<a\le1-r$. Apply~\eqref{eq:env} at $q=r$
and $t=1-r$. Using $Y(r+a,r+a)\ge Y(r+a,r)$ gives
\[
  E(r+a)\ge H(r)+a(1-\mu-W(1-r))-P(r).
\]
We can replace $E(r+a)$ by $H(r+a)$ on the left. Indeed, the
right-hand side is affine in $a$, nonpositive at zero and at
$a=1-r$ bounded by $E(1)\le-k$.

At $r=0$ we obtain $H(a)\ge a(1-\mu-g)$. For $a\le r\le1-a$
apply the inequality on both sides of the fork $(r,1-r)$. The
arguments of the two allocation functions are complementary.
By~\eqref{eq:comp} and~\eqref{eq:budget},
\[
  H(r+a)-H(r)+H(1-r+a)-H(1-r)\ge a(2-g-2\mu)-k.
\]
Set $a=1/n$ and sum over $r=a,2a,\ldots,(n-1)a$. Both sums telescope,
one in reverse order. For $n=1$ the sums are empty. Thus
\[
   (n-1)\bigl(a(2-g-2\mu)-k\bigr)
        \le 2(H(1)-H(a))\le -2k-2a(1-\mu-g).
\]
Rearrangement gives
\begin{equation}\label{eq:mesh}
           2-(g+2\mu)\le g/n+(n-3)k .
\end{equation}

\subsection{How fast can the potential decrease?}

Suppose for a contradiction that $g+2\mu\le7/4$. We may enlarge
the shared budget to $G=7/4-2\mu$ while keeping the functions fixed.
Use~\eqref{eq:mesh} with $G$ in place of $g$. Taking $n=3$ gives
$G\ge3/4$, so $\mu\le1/2$. For $c_0=\mu-k$, taking $n=4,5,6$
gives, respectively,
\begin{equation}\label{eq:three}
 c_0\le \frac{\mu}{2}+\frac3{16},\qquad
 c_0\le \frac{4\mu}{5}+\frac1{20},\qquad
 c_0\le \frac{8\mu}{9}+\frac1{72}.
\end{equation}

Consider the single fork $(1,0)$ and denote its functions by
$(W,P)$ and $(Z,Q)$. Write $f(r)=Y(r,0)$. We have $f(0)=1$ and
$f(1)\le c_0<1/2$. Also $f(1)\ge0$ by~\eqref{eq:env} with
$q=r=t=0$ and $a=1$. Both sides admit $q=0$. Hence whenever
$0\le l\le u\le1$ and $f(l)\ge0$,
\begin{equation}\label{eq:speed}
    f(l)-f(u)\le (u-l)\min\{W(f(l)),Z(f(l))\}.
\end{equation}
We use the word \emph{time} for the length $u-l$.

\step{Crossing the middle interval}
Choose $a$ with $f(a)=1-c_0$. To descend from $1-c_0$ to $c_0$
requires time at least $2(1-2c_0)/G$. To see this, divide the
descent into $N$ steps of equal height $h=(1-2c_0)/N$, taking
successive first hitting times after $a$. The starting levels
$1-c_0-ih$, $1\le i\le N-1$, occur in complementary pairs, by
matching index $i$ to $N-i$. If the corresponding times are
$d_i,d_{N-i}$, then by~\eqref{eq:speed} and~\eqref{eq:comp},
\[
     h/d_i+h/d_{N-i}\le G,\qquad d_i+d_{N-i}\ge 4h/G .
\]
This holds also for a level paired with itself. Summing over
$i=1,\ldots,N-1$ gives $\sum_{i=1}^{N-1}d_i\ge
2(1-1/N)(1-2c_0)/G$. We omitted only the first step. Letting
$N$ tend to infinity proves the assertion. Consequently
$Ga\le G+4c_0-2$.

Let $v$ be the first time at which $Gv+4f(v)=G+2$. Such a time
exists in $[0,a]$ by continuity, since $G<2$. Put $c=1-f(v)$ and
$\delta=G+3c-2$. Then
\begin{equation}\label{eq:crossing}
  Gv-c=\delta\ge0,\qquad 0<c\le c_0,\qquad
  f(r)\ge\min\{1-c,1-Gr+\delta\}.
\end{equation}
Indeed, $Gv=G+4c-2\le Ga$ gives $c\le c_0$, and applying
\eqref{eq:speed} from $0$ to $v$ gives $c\le Gv$. This implies
$c>0$ since $G<2$. Before $v$ use the first crossing property,
and after $v$ use~\eqref{eq:speed} from $v$ to $r$.

\step{The cost imposed by the other branch}
Let $B=1+\mu-3c$ and $p=1-c-\mu$. Both are positive since
$c\le\mu\le1/2$ and $c<1/2$. For any $0<w\le1$, use the first
branch with $r=q=1-w$ and a batch of size $w$. For $0\le x\le c$,
\eqref{eq:env} gives
\begin{equation}\label{eq:endtest}
              \min\{p,Gw-B,x-\mu w\}\le w W(x).
\end{equation}
In fact $Y(1,r)\le\mu-k$ and $P(r)\le k$, so
$wW(x)\ge Y(r,r)-\mu-[Y(r,r)-\mu r-x]_+$. If the positive part
is active this gives $x-\mu w$. Otherwise use
$Y(r,r)\ge f(r)$ and~\eqref{eq:crossing}.

Choose
\[
 w=\min\left\{\frac{p+B}{G},\frac{x+B}{G+\mu}\right\}.
\]
We have $p+B=2-4c\le G$ by~\eqref{eq:crossing}. Now $Gw-B$ is
a minimum in~\eqref{eq:endtest}. Put
\[
       K=(G+\mu)B,\qquad R=(G+\mu)p,\qquad
       A(x)=\min\{R,[Gx-\mu B]_+\}.
\]
Then, with $z=W(x)$,
\begin{equation}\label{eq:coupled}
                         A(x)(G-z)\le Kz .
\end{equation}
For the first choice of $w$ we get $p(G-z)\le Bz$ directly.
For the second, $(x+B)(G-z)\le (G+\mu)B$ gives
$(Gx-\mu B)(G-z)\le Kz$.

\step{The time spent above $1-c$}
Consider a step of height $h$ from level $1-x$ to $1-x-h$, taking
time $d$. This time use the second branch in~\eqref{eq:speed}.
By complementarity $h\le d(G-z)$. Multiplying by $K+A(x)$ and
using~\eqref{eq:coupled} gives
\[
                    h(K+A(x))\le dKG .
\]
Divide the descent from $1$ to $1-c$ into equal steps, using
successive hitting times up to $v$. Summing and taking the limit gives
$\int_0^c A(x)\,dx\le K(Gv-c)=K\delta$. We integrate only the
continuous piecewise linear function $A$. With $U=Gc-\mu B$ this
says
\begin{equation}\label{eq:area}
                  [U]_+^2-[U-R]_+^2\le 2GK\delta .
\end{equation}

\subsection{The contradiction}

We include the algebra showing that~\eqref{eq:area} contradicts
\eqref{eq:three}. Set
\[
 X=2G\delta,\quad Y_0=K/4,\quad L=\tfrac72(c-\tfrac{25}{64}),
             \quad S=U-X-Y_0 .
\]
Then $L-(U-R)=(16\mu-7)^2/128$. We claim that
\begin{equation}\label{eq:threeest}
              S>0,\qquad S>\tfrac37 L,\qquad U>\tfrac{29}{21}L .
\end{equation}
All three differences are decreasing affine functions of $c$ for
$0\le\mu\le1/2$. Substituting the indicated bound from
\eqref{eq:three} for $c$ gives the following lower bounds.
\[
\begin{array}{ccl}
 \text{Expression}&\text{Bound used}&\text{Lower bound}\\ \hline
 S & n=6 & 7(352\mu^2-268\mu+55)/1152\\
 S-3L/7 & n=5 & 3(224\mu^2-368\mu+123)/640\quad(\mu\le11/24)\\
 S-3L/7 & n=4 & (-672\mu^2+676\mu-167)/256\quad(\mu\ge11/24)\\
 U-29L/21 & n=4 & (-192\mu^2-904\mu+503)/384
\end{array}
\]
The first quadratic has negative discriminant. The second decreases
on its interval and the last two are concave. Checking the relevant
endpoints proves~\eqref{eq:threeest}.

Finally, $X,Y_0\ge0$. With $L_+=[L]_+$ we have
$X+Y_0<U-3L_+/7$ and $U\ge29L_+/21$. Consequently
\[
  2GK\delta=4XY_0\le (X+Y_0)^2
    < (U-3L_+/7)^2\le U^2-L_+^2
    \le [U]_+^2-[U-R]_+^2 .
\]
The penultimate inequality uses $2(3/7)(29/21)=1+(3/7)^2$.
This contradicts~\eqref{eq:area} and proves Theorem~\ref{thm:barrier}.
\end{document}